\documentclass[review,3p,preprint,11pt,fleqn,sort&compress]{elsarticle}
\usepackage[T1]{fontenc}
\usepackage{lmodern}
\usepackage{etoolbox}
\AtBeginEnvironment{tabular}{\small}
\usepackage{placeins}
\usepackage{float}
\usepackage{setspace}
\usepackage{caption} 
\usepackage{amssymb}
\usepackage{graphicx} 
\usepackage{multirow}
\usepackage{amsmath}
\usepackage{algorithm}
\usepackage{algpseudocode}
\usepackage[title]{appendix}
\usepackage{booktabs}
\usepackage{array}

\newcommand{\sei}{\mathrm{SEI}}
\newcommand{\lam}{\mathrm{LAM}}
\newcommand{\pl}{\mathrm{pl}}
\newcommand{\dl}{\mathrm{dl}}
\newcommand{\crack}{\mathrm{cr}}
\newcommand{\acc}{\mathrm{acc}}
\newcommand{\full}{\mathrm{full}}
\newcommand{\macs}{MACS}
\newcommand{\macsfull}{Mechanism-Aware Cycle Skipping}
\newcommand{\incl}{$\circ$}
\newcommand{\excl}{$\times$}

\graphicspath{{figures/}}
\allowdisplaybreaks
\journal{Journal of Power Sources}

\begin{document}
\begin{frontmatter}
\title{Mechanism-aware cycle skipping with discrepancy correction for Bayesian calibration of lithium-ion battery degradation models}

\author[YONSEI]{Kyeongeun Cho}
\author[YONSEI]{Kyunghyun Kim}
\author[YONSEI,YONSEI2,IN2CSI]{Jung-Il Choi\corref{cor1}}\ead{jic@yonsei.ac.kr}
\address[YONSEI]{School of Mathematics and Computing (Computational Science and Engineering), Yonsei University, Seoul 03722, Republic of Korea}
\address[YONSEI2]{Department of Battery Engineering, Yonsei University, Seoul 03722, Republic of Korea}
\address[IN2CSI]{Innovative \& Intelligent Computational Science Institute (IN2CSI), Yonsei University, Seoul 03722, Republic of Korea}
\cortext[cor1]{Corresponding author.}

\begin{abstract}
Bayesian calibration of lithium-ion battery degradation models requires repeated lifetime simulations, making the forward solver a major computational bottleneck. We develop mechanism-aware cycle skipping (MACS) with iterative discrepancy correction for a single-particle model with electrolyte dynamics and coupled degradation mechanisms. MACS combines reduced evolution laws for slow degradation states with lithium-inventory corrections and periodically resolved anchor cycles. In nominal repeated-cycle tests, capacity errors at resolved cycles remain below $0.2\,\%$, with per-evaluation speedups of $4.1$--$15.1\times$. Iterative mean correction accounts for the remaining solver discrepancy by updating its value at posterior estimates. In a synthetic case, two additional reference evaluations bring the accelerated posterior for the loss-of-active-material parameter closer to the posterior obtained with the cycle-resolved solver. Capacity-loss measurements from an LG M50T cell provide more information about the effective solid-electrolyte-interphase growth parameter than about the dead-lithium conversion and crack-growth parameters. The framework combines mechanism-specific acceleration with local error correction to provide a computationally efficient approach to approximate Bayesian calibration of coupled battery degradation models.
\end{abstract}


\end{frontmatter}

\section{Introduction}
\label{sec:intro}

Identifying the degradation mechanisms that limit lithium-ion battery life requires information about the internal aging state of the cell~\cite{birkl2017degradation,edge2021degradation}. Data-driven methods can predict lifetime from early-cycle features~\cite{severson2019data}, and mechanism--data fusion methods can infer degradation indicators from measured charge--discharge signals~\cite{guo2026fusion}. However, a predicted lifetime does not by itself specify the internal states required by a physical aging model, while mechanism--data fusion still requires calibrated physics to map measured signals to degradation mechanisms. Physics-based models provide this connection by representing the mechanisms and their coupled evolution explicitly, although different mechanism combinations can fit the same limited aging data~\cite{reniers2019degradationmodels}. The corresponding degradation rate constants are not measured directly and must instead be estimated by repeatedly solving the aging model within an optimization or sampling procedure. For a 300-cycle horizon, a Bayesian analysis with tens of thousands of likelihood evaluations entails several million cycle integrations, making repeated lifetime simulation the principal computational barrier for this calibration problem.

This repeated-cycle structure has motivated methods that advance slow degradation states across blocks of unresolved cycles. Mayur et al.~\cite{mayur2015modeling} introduced time upscaling for fuel-cell durability, and Kupper et al.~\cite{kupper2018end} applied fixed-step inter-cycle extrapolation to lithium-ion aging. Sulzer et al.~\cite{sulzer2021accelerated} then selected the jump length adaptively from degradation-rate histories, while later extensions incorporated intra-cycle degradation mechanisms and multi-output parameter tuning~\cite{pannala2022methodology,pannala2024consistent}. High-throughput parallel computing provides a complementary strategy~\cite{li2024million} and has supported both the parameterization of multi-mechanism lifetime models~\cite{li2025dmimportance} and distributed Bayesian analysis~\cite{bills2023massively}. These strategies reduce the number of explicitly resolved cycles or distribute independent model evaluations. In a coupled degradation model, however, each slow state follows its own evolution law, so the operator that advances each state is as consequential as the number of cycles that are resolved.

For parameter inference, acceleration is useful only if it preserves the mapping from degradation parameters to measured outputs. Physics-based battery models are commonly parameterized from input--output data, although the identifiable parameter subset depends on the experiment and the model assumptions~\cite{andersson2022parametrization}. Parameter estimation has been applied to capacity fade in reformulated Newman-type models~\cite{ramadesigan2011parameter}, and Bayesian calibration has been applied to electrochemical--thermal models~\cite{tagade2016bayesian} and single-particle models with electrolyte dynamics~\cite{aitio2020bayesian,kim2023bayesian_pi}. To reduce the inference cost, likelihood-free and quadrature-based methods decrease the required number of forward evaluations~\cite{kuhn2023bayesian,kuhn2026primer}, while PyBOP provides an open-source implementation framework~\cite{planden2025pybop}. Identifiability analyses determine which parameters can be constrained by the available observations~\cite{choi2022identifiability,berliner2021nonlinear}. For aging models, parameter inference includes particle filtering with a reduced-order life model~\cite{bi2020aging}, sample-efficient Bayesian calibration of solid-electrolyte-interphase (SEI) growth~\cite{philipp2025inverse}, and Markov chain Monte Carlo (MCMC) analysis of diagnostic cycles from automotive cells~\cite{berliner2025aging}. These approaches support inference of physics-based aging parameters from cycling data, but do not quantify the posterior error introduced by an inter-cycle accelerated solver.

Even small forward discrepancies of an accelerated solver can bias parameter estimates, so acceleration error must be treated within the inverse problem. Bayesian approximation-error methods include the accurate--reduced model discrepancy in the observation model~\cite{arridge2006approximation,kaipio2007statistical}, and reduction-error models apply the same principle to reduced-basis posteriors~\cite{manzoni2016reduction}. Iterative and posterior-informed methods update the error model near the inferred parameters~\cite{calvetti2018iterative,maclaren2020posterior}, whereas delayed-acceptance MCMC evaluates proposals that pass the first stage with the accurate model and preserves the reference target distribution~\cite{christen2005approximation,cui2019stochastic}. Trained forward-map emulators have also been used in battery inference~\cite{hassanaly2024pinn}. However, these approaches do not directly examine the repeated-cycle discrepancy generated by accelerating a multi-mechanism battery model.

The central question is therefore whether a cycle-skipping solver reproduces the posterior obtained with a cycle-resolved reference solver. Forward trajectory error alone cannot answer this question because a systematic discrepancy can accumulate coherently across repeated observations while the effective scale of independent measurement noise decreases as $1/\sqrt{n}$. Increasingly informative data can then concentrate the posterior around a biased value, as predicted by model-discrepancy theory when calibration treats an approximate model as exact~\cite{kennedy2001bayesian,brynjarsdottir2014learning}.

We address this question by developing \macs\ (\macsfull) for the single-particle model with electrolyte (SPMe) coupled to the degradation model of O'Kane et al.~\cite{o2022lithium}, with an operator matched to each slow state's evolution law and periodically resolved anchor cycles. The analysis measures the resulting discrepancy through the likelihood observation operator and compares accelerated inference with direct reference-model MCMC. A pointwise approximation-error correction then tests how far a small reference-evaluation budget can improve posterior agreement, alongside assessments of trajectory accuracy, diagnostic sensitivities, computational cost, and predictive error. Because the observations in these tests comprise nominal and shifted-truth synthetic data generated by the reference solver, the results measure recovery of reference-model inference under the tested conditions rather than identification of physical-cell parameters. We then apply the procedure to the public cycling record of an LG M50T cell~\cite{kirkaldy2024lithium} to assess which degradation parameters the measurements inform and how well the model predicts capacity loss beyond the calibration window.

The remainder of this paper is organized as follows. Section~\ref{sec:methods} presents the degradation model, accelerated solver, and Bayesian calibration. Section~\ref{sec:results} presents and discusses forward accuracy, posterior bias and correction, practical equivalence, and the application to measured cycling data. Section~\ref{sec:conclusions} summarizes the findings and outlines further development.

\section{Methods}
\label{sec:methods}

\subsection{Physics-based degradation model}
\label{sec:model}

We couple the SPMe~\cite{marquis2019asymptotic} to the degradation model of O'Kane et al.~\cite{o2022lithium}, who group degradation into four mechanisms. For cycle skipping, we distinguish six processes within that model. These comprise solvent-diffusion-limited SEI growth, lithium plating and stripping, dead-lithium formation, particle cracking, SEI growth on crack surfaces, and stress-driven loss of active material (LAM) in both electrodes. They modify the negative-electrode porosity $\varepsilon_{e,n}$, active-material fractions $\varepsilon_{s,i}$, film resistance, and lithium inventory. The model uses the Chen et al. parameterization~\cite{chen2020development} for a commercial LG~M50 cylindrical cell. The isothermal calculations of the synthetic study use $T=298.15$\,K and a four-step constant-current protocol. Each cycle consists of a 1\,C discharge to $2.5$\,V, a 1\,h rest, a 1\,C charge to $4.2$\,V, and a second 1\,h rest. Here, 1\,C corresponds to $5.0$\,A.

\begin{table*}[t!]
\centering
\small
\caption{Governing-equation summary of the coupled SPMe--degradation model.
Equations through which an estimated parameter acts are displayed in the text
(Eqs.~\eqref{eq:sei}--\eqref{eq:lam}); the closures below complete the model
and follow O'Kane et al.~\cite{o2022lithium}, with intercalation kinetics in the
Butler--Volmer form of the SPMe~\cite{marquis2019asymptotic} and particle cracking
after the stress-intensity form of Refs.~\cite{deshpande2012battery,ai2020electrochemical}.
}
\label{tab:gov}
\begin{tabular}{@{}>{\raggedright\arraybackslash}p{3.4cm} >{\raggedright\arraybackslash}p{7.1cm} >{\raggedright\arraybackslash}p{5.0cm}@{}}
\toprule
Physics & Governing equation & Coupling to degradation \\
\midrule
Solid diffusion &
$\partial_t c_{s,i}=r^{-2}\partial_r(r^2 D_{s,i}^{\mathrm{eff}}\partial_r c_{s,i})$;
$-D_{s,i}^{\mathrm{eff}}\partial_r c_{s,i}|_{R_{s,i}}=j_i^{\mathrm{int}}/F$ &
$D_{s,i}^{\mathrm{eff}}$: stress-assisted diffusivity~\cite{ai2020electrochemical};
LAM lowers $a_i=3\varepsilon_{s,i}/R_{s,i}$ \\[2pt]
Electrolyte mass &
$\partial_t(\varepsilon_e c_e)=\partial_x(D_e^{\mathrm{eff}}\partial_x c_e)
+\frac{1-t_+^0}{F}s_e$ &
$s_e=a_ij_i^{\mathrm{tot}}$: interfacial current per unit electrode volume \\[2pt]
Current split &
$j_n^{\mathrm{int}}=j_n^{\mathrm{tot}}-j_n^{\sei}$,\quad
$j_n^{\sei}=-c_{\mathrm{sol},0}D_{\mathrm{sol}}F/l_{\sei}$ &
SEI current diverts charge from intercalation \\[2pt]
Plating/stripping &
$j_n^{\pl}/F=k_{\pl}\bigl[c_{\pl}e^{\alpha_a F\eta_{\pl}/RT}
-c_{e,n}e^{-\alpha_c F\eta_{\pl}/RT}\bigr]$ &
feeds $c_{\pl}$, hence dead Li via Eq.~\eqref{eq:deadli}; films $l_{\pl}$, $l_{\dl}$ \\[2pt]
Surface stress &
$\sigma_t=\dfrac{\Omega E}{3(1-\nu)}\bigl(\bar c_s-c_s^{\mathrm{surf}}\bigr)$ &
drives cracking Eq.~\eqref{eq:paris} and LAM Eq.~\eqref{eq:lam} \\[2pt]
Crack-surface SEI current &
$j_{\crack,\sei}=-c_{\mathrm{sol},0}D_{\mathrm{sol}}F/l_{\crack,\sei}$ &
The crack-to-particle area ratio $a_{\crack}/a_n$ weights $l_{\crack,\sei}$ in $l_{\mathrm{film}}$. \\[2pt]
Porosity &
$\Delta\varepsilon_{e,n}=-a_n\,\Delta l_{\mathrm{film}}$; $l_{\mathrm{film}}=l_{\sei}+(a_{\crack}/a_n)\,l_{\crack,\sei}+l_{\pl}+l_{\dl}$ &
film growth occludes pores $\to$ electrolyte transport \\[2pt]
Film overpotential &
$\eta_{\mathrm{film}}=-\rho_{\sei}\,l_{\mathrm{film}}\,j_n^{\mathrm{tot}}$ &
enters $R_{\mathrm{film}}$ in Eq.~\eqref{eq:voltage} \\
\bottomrule
\end{tabular}
\end{table*}

Table~\ref{tab:gov} summarizes solid and electrolyte transport, interfacial kinetics, mechanical stress, and the degradation feedback. The formulation follows O'Kane et al.~\cite{o2022lithium} unless stated otherwise. A~finite-volume method discretizes the transport equations. Crank--Nicolson updates advance solid and electrolyte diffusion, and a staggered Crank--Nicolson update advances plating. Explicit Euler updates advance cracking, crack-surface SEI growth, and LAM, while solvent-diffusion SEI growth follows its analytic $\sqrt{t}$ law. The reference solver discretizes the negative electrode, separator, and positive electrode with 85, 12, and 76 control volumes and each particle with 50 radial nodes, and it limits the time step to 30\,s under constant current and to 1800\,s at rest. All synthetic data and reference posteriors are generated with this discretization. The following equations identify the action of each estimated parameter and the states advanced directly by \macs.

The four estimated parameters act through four degradation laws. SEI thickness follows the solvent-diffusion-limited law~\cite{single2017revealing,yang2017modeling}
\begin{equation}
\frac{d\,l_{\sei}}{dt}=\frac{K_{\sei}}{l_{\sei}}
\;\;\Longrightarrow\;\;
l_{\sei}(t)=\bigl(l_{\sei,0}^{2}+2K_{\sei}\,t\bigr)^{1/2},
\qquad K_{\sei}=c_{\mathrm{sol},0}\,D_{\mathrm{sol}}\,\bar v_{\sei},
\label{eq:sei}
\end{equation}
so the solvent concentration $c_{\mathrm{sol},0}$ stands in for the product $c_{\mathrm{sol},0}D_{\mathrm{sol}}$ (Section~\ref{subsec:estprob}). Plated lithium $c_{\pl}$ can be stripped during cycling~\cite{yang2017modeling,okane2020physical}. Following O'Kane et al.~\cite{o2022lithium}, we model the irreversible conversion of plated lithium to dead lithium with a rate coefficient inversely proportional to SEI thickness,
\begin{equation}
\frac{d\,c_{\dl}}{dt}=\gamma(l_{\sei})\,c_{\pl},
\qquad
\gamma(l_{\sei})=\gamma_0\,\frac{l_{\sei,0}}{l_{\sei}} .
\label{eq:deadli}
\end{equation}
Particle cracking in the negative electrode follows a Paris-type fatigue law~\cite{purewal2014degradation,deshpande2012battery} in the stress-intensity range built from the tangential surface stress $\sigma_t$ (Table~\ref{tab:gov}),
\begin{equation}
\frac{d\,l_{\crack}}{dN}
= k_{\crack}\,\bigl(\sigma_t\, b_{\crack}\sqrt{\pi\,l_{\crack}}\bigr)^{m_{\crack}},
\qquad \sigma_t\ge 0,
\label{eq:paris}
\end{equation}
and fresh crack surface grows its own SEI film through a competition of diffusion-limited growth and geometric dilution~\cite{deshpande2012battery},
\begin{equation}
\frac{d\,l_{\crack,\sei}}{dt}
= \frac{K_{\sei}}{l_{\crack,\sei}}
+\frac{d l_{\crack}}{dt}\,
\frac{l_{\crack,\sei,0}-l_{\crack,\sei}}{l_{\crack}} ,
\label{eq:crsei}
\end{equation}
with $dl_{\crack}/dt$ the per-cycle increment of Eq.~\eqref{eq:paris} distributed over the cycle duration. Building on stress-based degradation models~\cite{laresgoiti2015modeling,reniers2019degradationmodels}, we use the tensile hydrostatic stress to describe loss of active material in each electrode following O'Kane et al.~\cite{o2022lithium},
\begin{equation}
\frac{d\,\varepsilon_{s,i}}{dt}
= -\,\beta_{\lam}\left(\frac{\sigma_{h,i}}{\sigma_{c,i}}\right)^{m_{\lam}},
\qquad
\sigma_{h,i}=\tfrac{1}{3}\bigl(\sigma_r+2\sigma_t\bigr)_{+},
\quad i\in\{n,p\},
\label{eq:lam}
\end{equation}
with prefactor $\beta_{\lam}$, electrode-specific critical stresses $\sigma_{c,i}$ (held at their reference values, not estimated), and $\sigma_r$, $\sigma_t$ the radial and tangential particle stresses of the spherical-particle solution of Ref.~\cite{ai2020electrochemical} (Table~\ref{tab:gov} lists the tangential surface stress that drives cracking); $(\cdot)_{+}$ denotes the positive part. The terminal voltage closes the system,
\begin{equation}
V(t)=U_p(\vartheta_p)-U_n(\vartheta_n)+\eta_{\mathrm{ct}}
+\eta_e(\mathbf{z})-I(t)\,R_{\mathrm{film}}(\mathbf{z}),
\label{eq:voltage}
\end{equation}
where $U_i$ is the open-circuit potential at the surface stoichiometry $\vartheta_i$ of electrode $i$; $\eta_{\mathrm{ct}}$ and $\eta_e$ are the charge-transfer and electrolyte overpotentials; $R_{\mathrm{film}}$ is the film resistance built up by SEI and plating-derived deposits; and $\mathbf z$ is the slow degradation state defined in Eq.~\eqref{eq:cyclemap} below.

The map for one cycle is
\begin{equation}
(\mathbf{u}_{k},\mathbf{z}_{k})\mapsto(\mathbf{u}_{k+1},\mathbf{z}_{k+1})
=\mathcal{F}(\mathbf{u}_{k},\mathbf{z}_{k};\boldsymbol{\theta},\mathcal{P}),
\label{eq:cyclemap}
\end{equation}
where $\mathbf{u}$ contains the fast solid-phase and electrolyte concentrations and potentials, and $\mathbf{z}$ contains the slow degradation states. The latter include the SEI and crack-film thicknesses, crack length, active-material fractions, negative-electrode porosity, and dead and plated lithium. The parameter vector $\boldsymbol{\theta}$ contains the four estimated parameters and the fixed literature values. The symbol $\mathcal{P}$ denotes the cycling protocol, under which the fast states vary within each cycle and must be resolved, whereas the slow states accumulate gradually and can be advanced over a block of cycles using the operators in Table~\ref{tab:states}. The reference solver integrates $\mathcal{F}$ cycle by cycle, with its output denoted by the superscript ``full.'' Because the reference solver resolves every cycle, its cost increases approximately in proportion to the simulation horizon.

For a two-step protocol without rest periods, the reference discharge capacity agrees with the PyBaMM implementation of the same degradation set~\cite{sulzer2021pybamm,o2022lithium} to within $0.04\,\%$ and $0.09\,\%$ at cycles 1 and 500. The with-rest refinement and cross-code comparisons are summarized in \ref{app:verification}. These checks concern numerical solutions, and the synthetic inference comparison targets the shared production discretization rather than a discretization-independent posterior or physical-cell validation.

\subsection{\macs: mechanism-aware cycle skipping}
\label{sec:macs}

\subsubsection{Cycle-skipping scheme}
\label{subsec:scheme}

\begin{figure*}[t!]
\centering
\includegraphics[width=\textwidth]{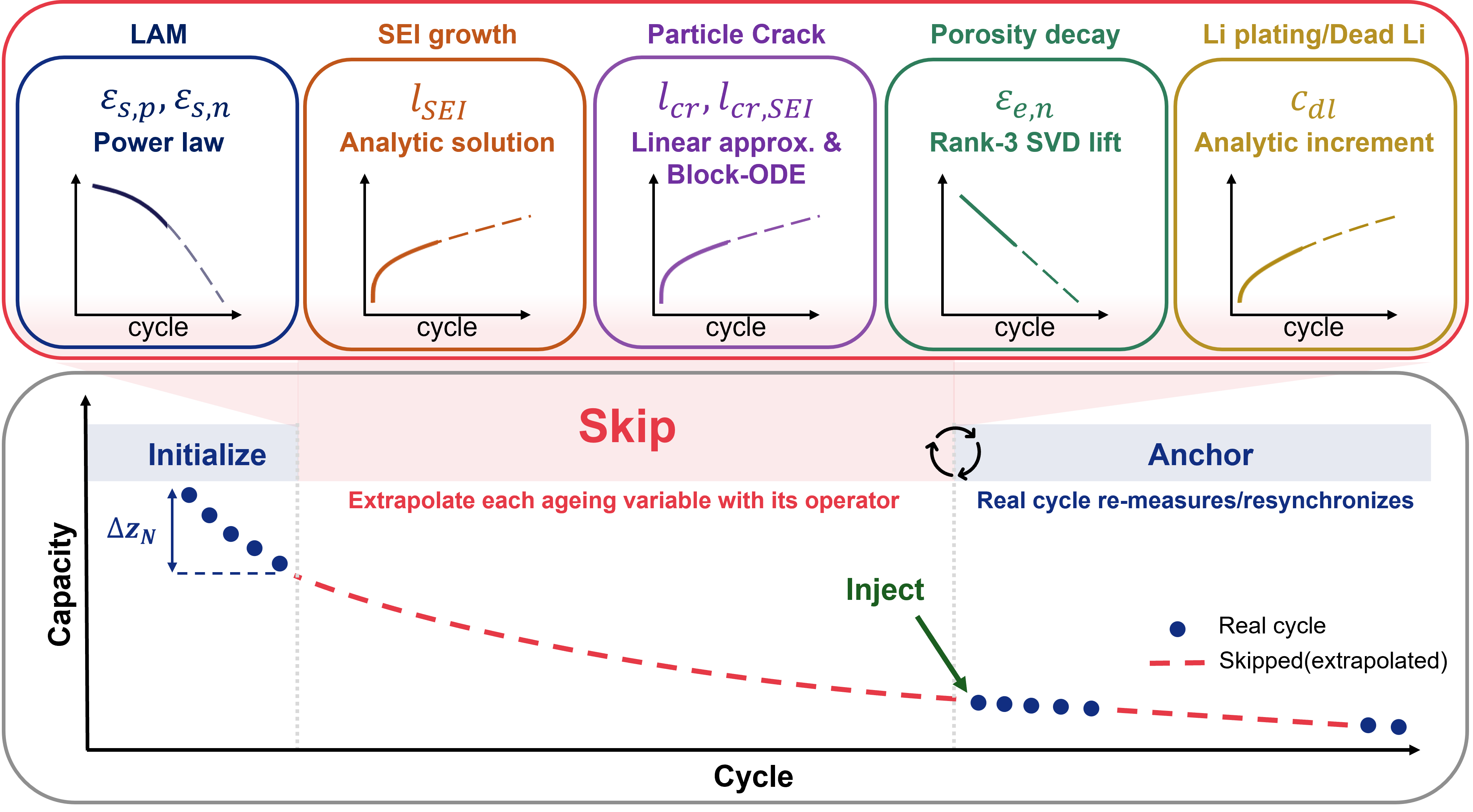}
\caption{Overview of the \macs\ accelerated aging solver. The upper
row shows the mechanism-specific operators listed in Table~\ref{tab:states}.
The lower panel shows the resolved-cycle initialization, skip, injection,
and anchor stages of Eq.~\eqref{eq:round}. Blue points denote resolved
cycles, and the red dashed line denotes the skipped evolution.}
\label{fig:macs}
\end{figure*}

\macs\ retains the warm-up/skip/anchor round structure of inter-cycle extrapolation methods~\cite{sulzer2021accelerated,pannala2022methodology} (Fig.~\ref{fig:macs}):
\begin{equation}
\underbrace{N_{\mathrm{w}}\ \text{real cycles}}_{\text{warm-up}}
\;\rightarrow\;
\underbrace{N_{\mathrm{skip}}\ \text{cycles extrapolated}}_{\text{skip block}}
\;\rightarrow\;
\underbrace{\text{state injection}}_{\text{consistency projection}}
\;\rightarrow\;
\underbrace{1\ \text{real cycle}}_{\text{anchor}}
\;\rightarrow\;\cdots
\label{eq:round}
\end{equation}
During warm-up and anchor cycles, the full coupled solution provides the local aging rates, capacity trend $Q(N)$, and conservation data required by the skip block. The anchor limits extrapolation drift and resynchronizes the slow states near the observation cycles, but endpoint agreement alone is insufficient because the likelihood also uses the intermediate trajectory.\label{subsec:skiplen} In the synthetic calibration, the resolved-cycle schedule is the same across parameter values. For voltage curves observed every $N_{\mathrm{obs}}=50$ cycles, each round uses $N_{\mathrm{w}}=5$ warm-up cycles and one anchor cycle. The first two blocks skip 5 and 22 cycles, respectively. Subsequent blocks skip $N_{\mathrm{skip}}=N_{\mathrm{obs}}-N_{\mathrm{w}}-1=44$ cycles, so each subsequent round spans one observation interval.

\begin{table*}[t!]
\centering
\footnotesize
\setlength{\tabcolsep}{9pt}
\renewcommand{\arraystretch}{1.3}
\caption{Slow degradation variables grouped by aging class, and the matching
\macs\ extrapolation operator. The fast electrochemical states
($c_s,c_e,\phi$) are resolved during warm-up and anchor cycles, not
within skipped cycles. Solid profiles are reused at injection.}
\label{tab:states}
\begin{tabular}{@{}>{\raggedright\arraybackslash}p{2.7cm} c >{\raggedright\arraybackslash}p{4.3cm} >{\raggedright\arraybackslash}p{5.4cm}@{}}
\toprule
Aging class & Variable & Characteristic and coupling & \macs\ operator (extrapolation) \\
\midrule
\multirow{2}{2.7cm}{Diffusion-limited growth}
 & $l_{\sei}$ & sublinear growth; rate independent of the other slow states & analytic: $l_{\sei}=\sqrt{l_{\sei,0}^2+2K_{\sei}\,t}$ \\
\cmidrule(l){2-4}
 & $l_{\crack,\sei}$ & coupled to $l_{\crack}$ (dilution) & block-ODE of Eq.~\eqref{eq:crsei} \\
\midrule
Self-accelerating loss & $\varepsilon_{s,n},\varepsilon_{s,p}$ & loss rate rises as fraction is depleted & power law $d\varepsilon/dN=-K\varepsilon^{-a}Q^{b}$ (Eq.~\eqref{eq:lamlaw}) \\
\midrule
Locally linear damage & $l_{\crack}$ & near-linear ($\propto l^{1.1}$); stress-set rate & linear fit $z_N=z_{\mathrm{last}}+\hat s\,(N-N_{\mathrm{last}})$ \\
\midrule
Film-derived state & $\bar\varepsilon_{e,n}$ & smooth cycle-mean trend; recomputed from $l_{\mathrm{film}}$ after injection & rank-3 SVD of the resolved-cycle slow-state means, injected as a uniform profile \\
\midrule
Irreversible accumulation & $c_{\dl}$ & irreversible; SEI clock $\times$ plating & template $\Delta c_{\dl}=\bar c_{\pl}\tfrac{\gamma_0 l_{\sei,0}}{K_{\sei}}\Delta l_{\sei}$ \\
\midrule
Reversible auxiliary & $c_{\pl}$ & reverses within a cycle; not accumulated & auxiliary linear fit (input only) \\
\bottomrule
\end{tabular}
\end{table*}

Each slow variable is advanced by an operator matched to its governing law, as summarized in Table~\ref{tab:states}. The SEI thickness follows the closed-form $\sqrt{t}$ solution of Eq.~\eqref{eq:sei}, and the active-material fractions follow the reduced LAM law in Section~\ref{subsec:lamlaw}. Crack length is extrapolated linearly from resolved-cycle data because its per-cycle growth is nearly linear over the tested range. This extrapolated length enters the block integration of the crack-surface SEI growth--dilution equation, preserving the $k_{\crack}$ sensitivity path examined in Section~\ref{subsec:cert}.

The dead-lithium update uses the analytic template obtained from Eq.~\eqref{eq:deadli}, with the SEI clock and the running mean of plated lithium. The lithium inventory balance uses a separate extrapolation of the combined plated- and dead-lithium inventory. The mean negative-electrode porosity is advanced with a rank-3 singular-value-decomposition reconstruction of the resolved-cycle slow-state means, but the reconstructed value only initializes the injected state: it does not enter $Q(N)$ or the lithium inventory balance, and from the first time step after injection the porosity is again computed from the film thickness (Table~\ref{tab:gov}).

The SVD basis is refitted at the start of each skip block using only resolved-cycle data, and every extrapolated block is screened for admissibility and monotonicity before state injection. In particular, $\varepsilon_{s,i}$ must not increase and $c_{\dl}$ must not decrease. The reduced LAM rate law in Section~\ref{subsec:lamlaw} and the two state-injection corrections in Section~\ref{subsec:inject} distinguish \macs\ from a uniform cycle jump.

\subsubsection{Reduced LAM rate law}
\label{subsec:lamlaw}

The microscopic LAM rate is nearly constant over a short interval, but it increases as the active-material fraction decreases. A linear extrapolation therefore misses the accumulated curvature over a long skip block. The scaling analysis in \ref{app:lamlaw} gives $\sigma_{h,i}\sim Q/\varepsilon_{s,i}$, where $Q$ is the discharge capacity of one cycle. We consequently represent the per-cycle loss by
\begin{equation}
\frac{d\varepsilon_{s,i}}{dN}
= -\,K\;\varepsilon_{s,i}^{-a}\,Q^{\,b}.
\label{eq:lamlaw}
\end{equation}
The scaling determines the functional form but not the exponents, which depend on the intra-particle concentration profile and discharge history. An offline regression of reference-solver trajectories for the target model and protocol gives $(a,b)=(1.7,\,0.75)$, as detailed in \ref{app:lamlaw}, and these exponents remain fixed during inference. A different model or protocol requires a new regression or an assessment of the resulting reference-minus-\macs\ discrepancy under the intended calibration and prediction conditions (Section~\ref{subsec:like}). During simulation, only the scalar prefactor is calibrated from the recent resolved cycles,
\begin{equation}
K=\operatorname*{median}_{k}\!\left[
\frac{-\Delta\varepsilon_{s,i,k}/\Delta N}
{\varepsilon_{s,i,k}^{-a}\,Q_{k}^{\,b}}\right],
\label{eq:K}
\end{equation}
where $k$ indexes the most recent pairs of resolved cycles, at most eight, with the first three cycles excluded once later pairs are available. The median of the ratios is used because the finite-difference decrements contain numerical variation. Within a skip block, $Q(N)$ is extrapolated linearly from the resolved-cycle capacities and restricted to $[0.3,1.2]Q_{\mathrm{last}}$ for cycle-by-cycle integration of Eq.~\eqref{eq:lamlaw}.

\subsubsection{Rescaling electrode concentration profiles after a cycle skip}
\label{subsec:inject}

After each skip block, the solver reuses the solid-phase concentration profiles from the last resolved cycle to initialize the next anchor cycle. Aging changes both the partition of lithium between electrodes and the total lithium inventory, so the reused profiles are inconsistent with the extrapolated degradation state. The correction rescales $c_s$ rather than $c_{\max}$ because the inventory $\sum_i\varepsilon_{s,i} L_i\bar c_i$ depends on $c_s$ but not on $c_{\max}$. Each injected mean concentration is rescaled to
\begin{equation}
\bar c_i^{\mathrm{target}}
=\bar c_i^{\mathrm{pred}}\;\frac{n_{\mathrm{target}}}
{n_{\mathrm{pred}}},
\qquad n_{\mathrm{pred}}=\sum_j \varepsilon_{s,j} L_j\,\bar c_j^{\mathrm{pred}},
\label{eq:inject}
\end{equation}
and the profile is multiplied by $\bar c_i^{\mathrm{target}}/\bar c_i^{\mathrm{last}}$. The electrode-specific prediction $\bar c_i^{\mathrm{pred}}$ sets the lithium partition. The common factor $n_{\mathrm{target}}/n_{\mathrm{pred}}$ enforces the target inventory when the injection ratios are not clipped. The clipping bounds in \ref{app:inject-clips} can limit this normalization.

\emph{Electrode rebalancing.} The drift of $\bar c_i$ contains an analytic contribution from SEI consumption and a contribution from LAM-induced rebalancing. After removal of the SEI contribution, the remaining signal is regressed against $\varepsilon_{s,n}$ rather than time. Evaluation at the injected active-material fraction gives $\bar c_i^{\mathrm{pred}}$ after the SEI contribution is restored. \ref{app:inject} gives the complete construction.

\emph{Inventory normalization.} Between resolved cycles, the particle inventory $n=\sum_i\varepsilon_{s,i} L_i\bar c_i$ changes through SEI consumption $\Delta N_{\sei}$, the plated and dead-lithium pool $\Delta G$, and the nominal LAM term $W\ge0$, the lithium held in the active material lost between the two cycles. Conservation over consecutive resolved-cycle pairs gives
\begin{equation}
-\Delta n-\Delta N_{\sei} \;=\; \gamma_G\,\Delta G+\gamma_{\lam}\,W.
\label{eq:ledger}
\end{equation}
A least-squares fit over recent pairs determines $\gamma_G$ and $\gamma_{\lam}$. Setting both coefficients to unity produces a $+13.7\,\%$ conservation error at $50\times$ the nominal LAM prefactor. The fitted coefficients reduce this error in that numerical stress test. The last resolved inventory and the extrapolated losses determine $n_{\mathrm{target}}$, as described in \ref{app:inject}.

The injection ratios equal unity when the predicted electrode means coincide with the reused means and the predicted inventory already equals the target. Exact advancement of the slow states does not by itself imply either condition because aging changes the electrode means and lithium inventory. State injection addresses the capacity error associated with the reused $c_s$ profile, and Section~\ref{subsec:ablation} compares variants with and without the reduced LAM law and lithium inventory balance using the same block length and resolved cycles.

\subsection{Bayesian calibration framework}
\label{sec:bayes}

\subsubsection{Estimated degradation parameters and their priors}
\label{subsec:estprob}

We estimate the four degradation parameters listed in Table~\ref{tab:aset}, comprising the SEI solvent concentration $c_{\mathrm{sol},0}$, dead-lithium conversion rate $\gamma_0$, crack-growth prefactor $k_{\crack}$, and LAM prefactor $\beta_{\lam}$. The set spans different levels of identifiability because capacity fade is most sensitive to $c_{\mathrm{sol},0}$ and $\beta_{\lam}$, whereas $\gamma_0$ and $k_{\crack}$ provide weakly identified test directions. The Morris and Sobol analyses in \ref{app:gsa} support this ordering for the accelerated model. Since Eq.~\eqref{eq:sei} contains $c_{\mathrm{sol},0}$ and $D_{\mathrm{sol}}$ only through their product, we estimate $c_{\mathrm{sol},0}$ as a proxy for this direction and hold $D_{\mathrm{sol}}$ fixed. The exponents $m_{\lam}$ and $m_{\crack}$ also remain fixed at their literature values, with identical fixed parameters in the data-generating and inference solvers to isolate the effect of solver approximation. Each parameter is estimated in base-ten logarithmic coordinates
\begin{equation}
x_j = \log_{10}\!\bigl(\theta_j/\theta_j^{\mathrm{ref}}\bigr).
\label{eq:logcoord}
\end{equation}
This transformation places multiplicative rate constants on a common additive scale. We assign independent zero-mean Gaussian priors with $\sigma_x=0.4/\ln 10\approx0.174$ and truncate them to $x_j\in[-1,1]$. One standard deviation corresponds to a factor of approximately 1.5 in $\theta_j$, and the truncation spans one decade on either side of the reference value. The resulting prior has a $95\,\%$ credible width $r_{\mathrm{CI}}\approx1.73$ in the ratio metric defined in Section~\ref{subsec:metrics}.

\begin{table}[t!]
\centering
\caption{Estimated parameters. $\theta^{\mathrm{ref}}$ is the reference
(nominal) point; the truth coincides with it in the nominal case and is
displaced from it in the shifted-truth cases. Estimation is in
$x=\log_{10}(\theta/\theta^{\mathrm{ref}})$. The identifiability
classification refers to the tested cycling protocol and observation
configurations with the remaining parameters fixed.}
\label{tab:aset}
\begin{tabular}{@{}llll@{}}
\toprule
Symbol & Mechanism & Identifiability & $\theta^{\mathrm{ref}}$ \\
\midrule
$c_{\mathrm{sol},0}$ & SEI growth & strong (proxy for $c_{\mathrm{sol},0}D_{\mathrm{sol}}$) & $2636$~mol\,m$^{-3}$ \\
$\gamma_0$ & dead lithium & weak probe & $1.0\times10^{-6}$~s$^{-1}$ \\
$k_{\crack}$ & particle cracking & weak probe & $3.9\times10^{-20}$~$\mathrm{m}\,(\mathrm{Pa}\,\mathrm{m}^{1/2})^{-m_{\crack}}$ \\
$\beta_{\lam}$ & LAM & strong & $2.78\times10^{-7}$~s$^{-1}$ \\
\bottomrule
\end{tabular}
\end{table}

\subsubsection{Synthetic observations}
\label{subsec:obs}

Synthetic observations generated with the reference solver provide known parameter truths for three observation configurations,
\begin{equation}
\underbrace{\text{L1: discharge capacity}}_{\text{capacity fade}},\qquad
\underbrace{\text{L2: discharge-}V}_{\text{curve shape}},\qquad
\underbrace{\text{L3}=\text{L2}+\text{charge-}V}_{\text{+\,charge signature}},
\label{eq:ladder}
\end{equation}
at 300- and 600-cycle horizons. Only L2 is a subset of L3, and neither voltage configuration appends the L1 capacity values, so the three configurations do not form a fully nested sequence. Each voltage curve is resampled at 30 points on a fixed elapsed-time grid defined by the first nominal cycle, from 0 to 3556.1\,s for discharge and from 0 to 2772.4\,s for charge. Points beyond a candidate cutoff take the cutoff voltage, so the fixed-grid representation also records changes in step duration. Data generation, both inference solvers, and discrepancy evaluation use the same observation-vector assembly. Capacity is sampled every 25 cycles and voltage every 50 cycles, and the accelerated solver reads each observation by linear interpolation between two bracketing resolved cycles rather than directly from an extrapolated block. One additional round provides the resolved-cycle bracket for the final observation. The resulting interpolation error is included in the measured discrepancy $g$ and contributes $0.44$ and $0.34$\,mV rms at 300 and 600 cycles.

The observations include independent Gaussian noise with $\sigma_Q=5$~mAh for capacity and $\sigma_V=1$~mV for voltage, drawn after resampling and shared at overlapping observation points across configurations. The test cases include the nominal truth $\mathbf x^\ast=0$ and shifted truths, with the primary shift $\mathbf x^\ast=(+0.05,-0.15,+0.20,-0.10)$ in the order listed in Table~\ref{tab:aset}. These shifts test a local correction away from its reference point but do not define a verified validity boundary in parameter space.

\subsubsection{Likelihood and iterative mean correction}
\label{subsec:like}

The reference solver generates $d_i=y_i^{\full}(x^\ast)+\epsilon_i$, where $\epsilon_i\sim\mathcal N(0,\sigma_i^2)$ and $\sigma_i\in\{\sigma_V,\sigma_Q\}$. The likelihood instead evaluates the accelerated prediction $y_i^{\acc}$, including the interpolated readout of Section~\ref{subsec:obs}. We define the solver discrepancy as $\delta_i(x)=y_i^{\full}(x)-y_i^{\acc}(x)$ and its value at the current reference point as $g_i=\delta_i(x_{\mathrm{ref}})$, referred to as the measured discrepancy or gap. The discrepancy $g$ is measured through the same observation pipeline used for the data, with its magnitude and sign structure reported in Section~\ref{subsec:gap}.

The baseline sets $\delta\equiv0$ and assumes independent Gaussian residuals,
\begin{equation}
\log L_{\mathrm{ind}}(x)=-\tfrac12\sum_i
\frac{\bigl(d_i-y_i^{\acc}(x)\bigr)^2}{\sigma_i^2},
\label{eq:uncorr}
\end{equation}
where $\sigma_i=\sigma_V$ for voltage and $\sigma_i=\sigma_Q$ for capacity. The expression omits additive terms independent of the inferred parameters. A nonzero systematic discrepancy can then be partly absorbed as parameter bias.

The observed discrepancy has a repeatable sign pattern within each half-cycle. We approximate $\delta(x)$ locally by $g$ and evaluate the same Gaussian likelihood with the shifted prediction $y_i^{\acc}(x)+g_i$,
\begin{equation}
\log L_{\mathrm{mc}}(x)=-\tfrac12\sum_i
\frac{\bigl(d_i-[\,y_i^{\acc}(x)+g_i\,]\bigr)^2}{\sigma_i^2}.
\label{eq:meancorr}
\end{equation}
The correction introduces no additional inferred parameter and reduces to Eq.~\eqref{eq:uncorr} when $g=0$. The corrected prediction equals the reference prediction at $x_{\mathrm{ref}}$ but remains approximate away from that point. During each sampling stage, the discrepancy vector is held fixed, so the correction shifts the predicted observations without changing the accelerated model's Jacobian. Agreement at the correction point therefore does not imply agreement of posterior curvature. This construction is a deterministic plug-in form of the enhanced approximation-error approach~\cite{arridge2006approximation,kaipio2007statistical}. Whereas Calvetti et al.~\cite{calvetti2018iterative} update a probabilistic model-error distribution using posterior information, the present iterative mean correction updates only the discrepancy mean measured at one posterior representative and retains the prescribed observation covariance. The simpler construction reduces the number of reference evaluations but does not represent uncertainty in the discrepancy distribution.

Starting from the uncorrected posterior, each iteration updates the reference point through one reference-solver evaluation at the current posterior median followed by recalibration of the accelerated model. Algorithm~\ref{alg:imc} summarizes this procedure, with $\hat{\mathbf x}_k$ denoting the componentwise posterior median and $w_{k,j}$ the marginal $95\,\%$ credible-interval width recomputed at iteration $k$. An optimizer-assisted variant is described alongside the computational costs in Section~\ref{sec:prescription}.

\begin{algorithm}[!tbp]
\caption{Iterative mean correction}
\label{alg:imc}
\begin{algorithmic}[1]
\Require data $d$; accelerated and reference solvers $y^{\acc}$, $y^{\full}$
\State Sample $\pi_0$ with $\mathrm{MCMC}(d;y^{\acc})$, set its median $\hat{\mathbf x}_0$, and set $k\gets0$
\Repeat
  \State $k \gets k+1$
  \State $\mathbf g^{(k)} \gets y^{\full}(\hat{\mathbf x}_{k-1}) - y^{\acc}(\hat{\mathbf x}_{k-1})$
  \State Sample $\pi_k$ with $\mathrm{MCMC}(d-\mathbf g^{(k)};y^{\acc})$
  \State Compute median $\hat{\mathbf x}_k$ and widths $w_{k,j}$ from $\pi_k$
\Until{$|\hat x_{k,j}-\hat x_{k-1,j}| < w_{k,j}/2$ for $j\in\{c_{\mathrm{sol},0},\beta_{\lam}\}$}
\State \Return posterior samples from $\pi_k$ and median $\hat{\mathbf x}_k$
\end{algorithmic}
\end{algorithm}

The iteration stops when the posterior-median step on each strongly identified axis is smaller than half of its credible-interval width. This criterion does not bound the remaining parameter bias, as demonstrated by the third shifted-truth case in Section~\ref{subsec:boundary}. We exclude the weakly identified pair $(\gamma_0,k_{\crack})$ from the stopping criterion because the observations leave a broad ridge in those directions. The relative interval width $r_{\mathrm{CI}}$ identifies the constrained axes as $c_{\mathrm{sol},0}$ and $\beta_{\lam}$ in the present campaign.

\subsubsection{Sampling, reference posterior, and evaluation metrics}
\label{subsec:mcmc}\label{subsec:metrics}
  
Posterior sampling uses the affine-invariant ensemble sampler \textup{emcee}~\cite{goodman2010ensemble,foremanmackey2013emcee}, with 44--128 walkers for 2000--3200 steps in accelerated runs and 1000 steps per correction iteration. The reference run uses 32 walkers for 1770 steps, and every chain is initialized from the prior rather than from a truth-centered neighborhood. The integrated autocorrelation time $\tau$~\cite{sokal1997monte} provides a sampling diagnostic, with a chain length of $50\tau$ on the identified axes serving as a heuristic target rather than a proof of convergence. With the first $50\,\%$ of each chain discarded as burn-in, the retained reference chain does not meet this target. \ref{app:conv} reports the autocorrelation estimates, median Monte Carlo standard errors, and available chain-extension and corrected-ensemble comparisons, with their finite-sampling limitations.

We compute a direct reference-model posterior for the primary 600-cycle L3 shifted-truth case, with its implementation-specific wall-clock cost reported in Table~\ref{tab:cost}. The calculation uses the same sampler and priors but evaluates $y^{\full}$ at every step, providing the reference marginal distributions for the accelerated posterior comparison. Other cases are evaluated against the known synthetic truth rather than against a direct reference posterior.

Each marginal posterior is summarized by its interval width and inclusion of the generating value. The interval width measures marginal parameter identifiability through the $95\,\%$ credible interval in the parameter-ratio metric,
\begin{equation}
r_{\mathrm{CI},j}=10^{\,x_j^{97.5}}-10^{\,x_j^{2.5}}
=\bigl(\theta_j^{97.5}-\theta_j^{2.5}\bigr)\big/\theta_j^{\mathrm{ref}},
\label{eq:rci}
\end{equation}
so $r_{\mathrm{CI}}\!\ll\!1$ marks a well-identified parameter, whereas a width near the prior value $r_{\mathrm{CI}}\!\approx\!1.73$ indicates limited marginal contraction. The binary truth-in indicator records whether the interval brackets the generating value,
\begin{equation}
\mathrm{truth\text{-}in}_j=\bigl[\,x_j^{2.5}\le x_j^\ast\le x_j^{97.5}\,\bigr].
\label{eq:truthin}
\end{equation}
Interval width and truth inclusion define four possible outcomes, with a narrow truth-inclusive interval representing the desired result and a wide truth-inclusive interval indicating limited information. Exclusion of the generating value from a narrow interval does not by itself identify solver-induced bias, which Section~\ref{sec:diagnosis} examines through comparison with reference-model inference. The comparison between two posterior marginals uses the Wasserstein-1 distance~\cite{villani2009optimal}, $W_1=\int\lvert F_j(x)-G_j(x)\rvert\,\mathrm dx$, where $F_j$ and $G_j$ are their cumulative distributions, so this posterior-to-posterior metric does not require the parameter truth. Truth inclusion in the finite synthetic cases is not a frequentist coverage estimate because each configuration is not repeated over independent noise realizations.

A region of practical equivalence (ROPE)~\cite{kruschke2018rejecting} provides a criterion for assessing the engineering effect of residual parameter bias. For the synthetic tests, an estimate is practically equivalent to the known truth when its terminal capacity lies within $\mathrm{tol}_{\mathrm{pred}}=\pm3\,\%$ of the truth-parameter forecast. This retrospective criterion evaluates predictions rather than parameter coordinates, with a mapped region that is wide along weakly identified directions and narrow along strongly identified directions. For measured data, Section~\ref{subsec:lg-validation} instead compares the posterior prediction with the part of the record excluded from the calibration likelihood.

\section{Results and discussion}
\label{sec:results}

\subsection{Forward fidelity, cost, and sensitivity}
\label{sec:macsval}
\label{subsec:cert}

\begin{figure}[t!]
\centering
\includegraphics[width=0.95\linewidth]{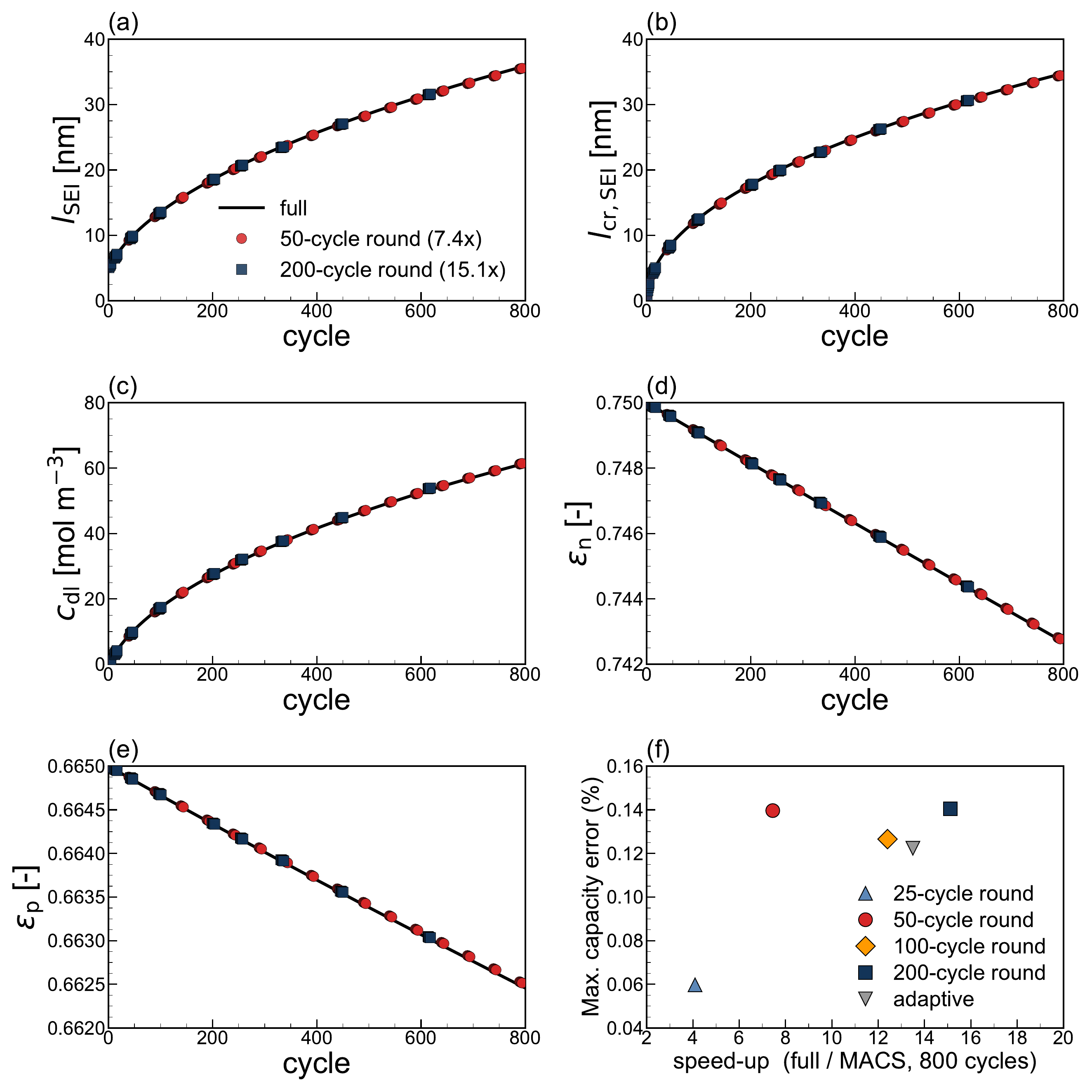}
\caption{Forward comparison of \macs\ and the cycle-resolved reference
over 800 cycles at nominal parameters. \textbf{(a)--(e)} SEI thickness,
crack-surface SEI thickness, dead-lithium concentration, and negative- and
positive-electrode active-material fractions: reference (black) and resolved
cycles of the 50-cycle (red circles) and 200-cycle (blue squares) rounds
($N_{\mathrm{skip}}=44$ and 194). \textbf{(f)} Maximum capacity error at resolved cycles, relative to the first-cycle reference capacity, versus
single-core speedup for rounds of 25--200 cycles and the adaptive controller.}
\label{fig:macsval}
\end{figure}

Figure~\ref{fig:macsval}(a)--(e) compares five slow degradation states over 800 cycles for rounds of 50 and 200 cycles ($N_{\mathrm{skip}}=44$ and 194; the first two blocks are shortened by the controller of \ref{app:inject-clips}), with both accelerated trajectories following the reference evolution of the SEI films, dead-lithium pool, and active-material fractions. At the inference block length, the largest capacity error at resolved cycles among the sampled corners of the $2\sigma$ prior box is $0.11\,\%$ at 300 cycles and $0.30\,\%$ at 600 cycles. These comparisons measure acceleration error relative to the cycle-resolved solver. At nominal parameters, the reference and PyBaMM discharge capacities differ by about $1\,\%$ at cycle 600 under the protocol with rest (\ref{app:verification}). The smaller differences reported in Section~\ref{sec:model} concern the no-rest protocol.

Figure~\ref{fig:macsval}(f) shows the nominal-parameter accuracy--cost relation for rounds of 25, 50, 100, and 200 cycles ($N_{\mathrm{skip}}=19$, 44, 94, and 194), chosen as divisors or multiples of the 50-cycle voltage-observation interval. Over this sweep the maximum error at resolved cycles, relative to the first-cycle reference capacity, remains below $0.2\,\%$, and the single-core speedup ranges from $4.1\times$ to $15.1\times$. Since the error does not increase monotonically with block length, the sweep selects an operating point under a fixed error budget rather than demonstrating a convergence rate. We use $N_{\mathrm{skip}}=44$, which gives $0.14\,\%$ nominal capacity error and a $7.4\times$ speedup, because its round period matches the observation interval. The adaptive controller is faster but changes the block length with $\boldsymbol{\theta}$ and is therefore excluded from inference. The same-core speedup serves as the primary performance measure, while Table~\ref{tab:cost} reports implementation-specific end-to-end wall-clock costs.

\begin{figure}[t!]
\centering
\includegraphics[width=0.8\linewidth]{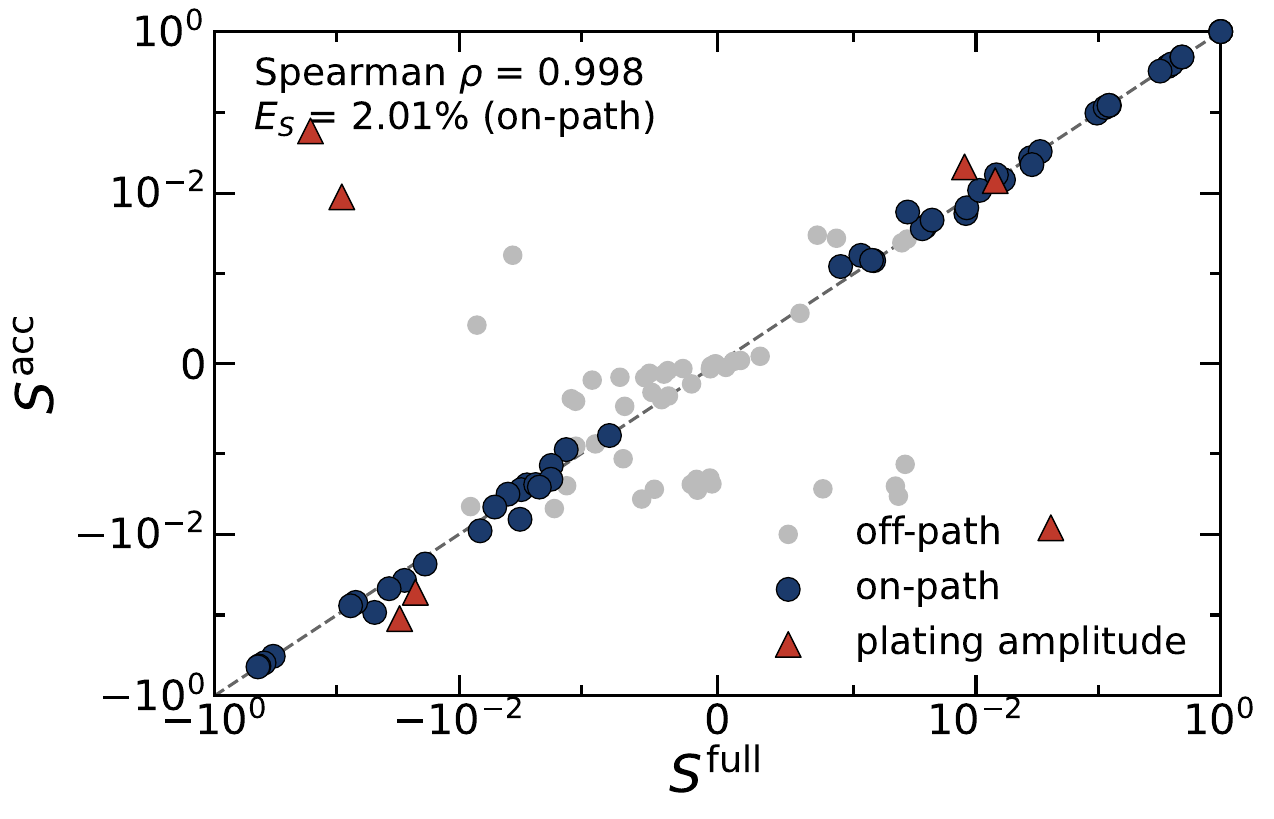}
\caption{Log-sensitivities of \macs\ and the reference solver at 600 cycles
under the with-rest protocol. Central differences use $\pm1\,\%$
perturbations, and the dashed line denotes equality. Blue symbols show the 52 on-path pairs used to calculate $E_S$ and the Spearman correlation. Red symbols show seven additional plating-amplitude pairs, included only in the expanded $E_S=11.2\,\%$ comparison. Grey symbols show 49 off-path pairs excluded from both error metrics.}
\label{fig:sens}
\end{figure}

We compare log-sensitivities $S_{ij}=\partial\log y_i/\partial\log\theta_j$ of diagnostic outputs using central differences at $\theta_j(1\pm0.01)$. The on-path entries $\mathcal I$ are selected by their physical action paths, and their relative error is $E_S=\lVert(S^{\acc}-S^{\full})_{\mathcal I}\rVert_F/\lVert S^{\full}_{\mathcal I}\rVert_F$, where $\lVert\cdot\rVert_F$ is the Frobenius norm and no magnitude floor is applied in the norm. Plating-amplitude pairs are retained only when $|S^{\full}|>5\times10^{-3}$, while 49 off-path pairs are displayed separately. For the 52 pairs excluding seven additional plating-amplitude pairs, Fig.~\ref{fig:sens} gives $E_S=2.0\,\%$ and Spearman correlation $\rho=0.998$. Including those seven pairs increases the error to $E_S=11.2\,\%$, whereas the 48-pair subset excluding all plating-amplitude quantities gives $E_S=0.59\,\%$ and $\rho=0.997$. The sensitivity agreement therefore depends on which diagnostic outputs are included.

The larger plating-amplitude differences reflect the cycle-mean representation of plated lithium in \macs, whereas the sensitivity of its irreversible product $c_{\dl}$ remains close to the reference result through 600 cycles. These local diagnostic sensitivities are distinct from the global output effects screened with \macs\ on ten axes in \ref{app:gsa} and do not bound the error in the observation Jacobian used for inference. At the two parameter points examined, the noise-weighted Jacobian columns of \macs\ and the reference solver differ by $4$--$13\,\%$ for discharge capacity and $9$--$33\,\%$ for voltage (Table~\ref{tab:verification}).

\subsection{Contributions of the \macs\ components}
\label{subsec:bench}\label{subsec:ablation}

To assess the contributions of the reduced LAM law and the lithium inventory balance, we disable each separately while retaining the same block length and resolved cycles. The baseline is a uniform cycle jump from which all three mechanism-aware components, including the electrode rebalancing, are removed. The 500-cycle sweep varies $\beta_{\lam}$ from its nominal value to $50\times$, whereas the tested $2\sigma$ prior box ends at approximately $2.2\times$. Factors up to $10\times$ lie within the marginal prior support, whereas $50\times$ lies outside it.

\begin{figure}[t!]
\centering
\includegraphics[width=\linewidth]{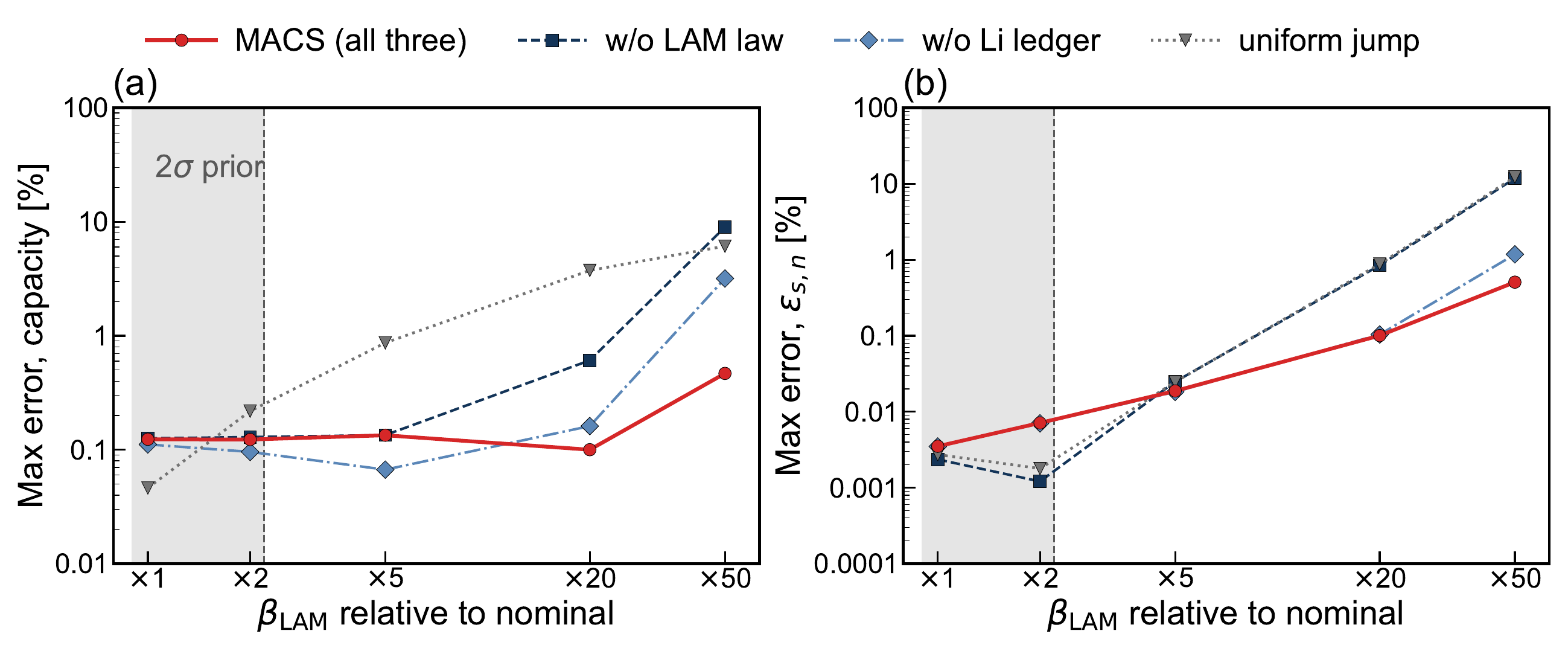}
\caption{Comparison of \macs\ variants using the same block length and resolved-cycle schedule
($500$-cycle with-rest runs, $\beta_{\lam}$ scaled from nominal to
$\times50$): \textbf{(a)} maximum capacity error and \textbf{(b)} maximum
$\varepsilon_{s,n}$ error against the cycle-resolved reference for the
complete \macs\ method (``all three''), the variants without the LAM law or the inventory correction (``w/o Li ledger''), and the uniform cycle-jump with all three components removed. The shaded
band marks the $2\sigma$ prior box (edge at $\approx\times2.2$). The $\times20$ and $\times50$ settings also occur in the exponent-regression cases of \ref{app:lamlaw-regression}.}
\label{fig:ablation}
\end{figure}

Figure~\ref{fig:ablation} shows that all variants keep the capacity error at or below $0.22\,\%$ at the tested LAM prefactors within the $2\sigma$ prior range, with substantial differences appearing in the strong-LAM numerical stress tests. At $50\times$, removal of the LAM law increases the capacity error by a factor of 19, and removal of the inventory correction increases it by a factor of 6.8. The complete \macs\ method remains below $0.5\,\%$ capacity error and $0.6\,\%$ error in $\varepsilon_{s,n}$ over the tested sweep. The $20\times$ and $50\times$ LAM settings also enter the exponent regression in \ref{app:lamlaw-regression}, so the component comparisons isolate their contributions at these settings but do not provide an independent test of the exponents outside the regression cases.

A separate comparison uses an independently configured cycle-skipping method. For a corrected slow-state implementation of the approach of Sulzer et al.~\cite{sulzer2021accelerated}, the nominal 600-cycle inference design requires 65 resolved cycles, compared with 89 for \macs. The corresponding capacity and voltage rms errors are $0.33\,\%$ and $1.34$\,mV for that baseline, compared with $0.13\,\%$ and $1.51$\,mV for \macs. This comparison shows a trade-off between capacity accuracy, voltage accuracy, and resolved-cycle cost, rather than a uniform advantage of either method.

The component comparisons show how the reduced LAM law and lithium inventory balance affect forward accuracy under the tested conditions. The complete \macs\ method retains the six degradation processes within an equation-based reduced solver, distinguishing its construction from fitted input--output emulators~\cite{sacks1989design,kennedy2000predicting,hassanaly2024pinn}.

\begin{figure}[t!]
\centering
\includegraphics[width=0.68\linewidth]{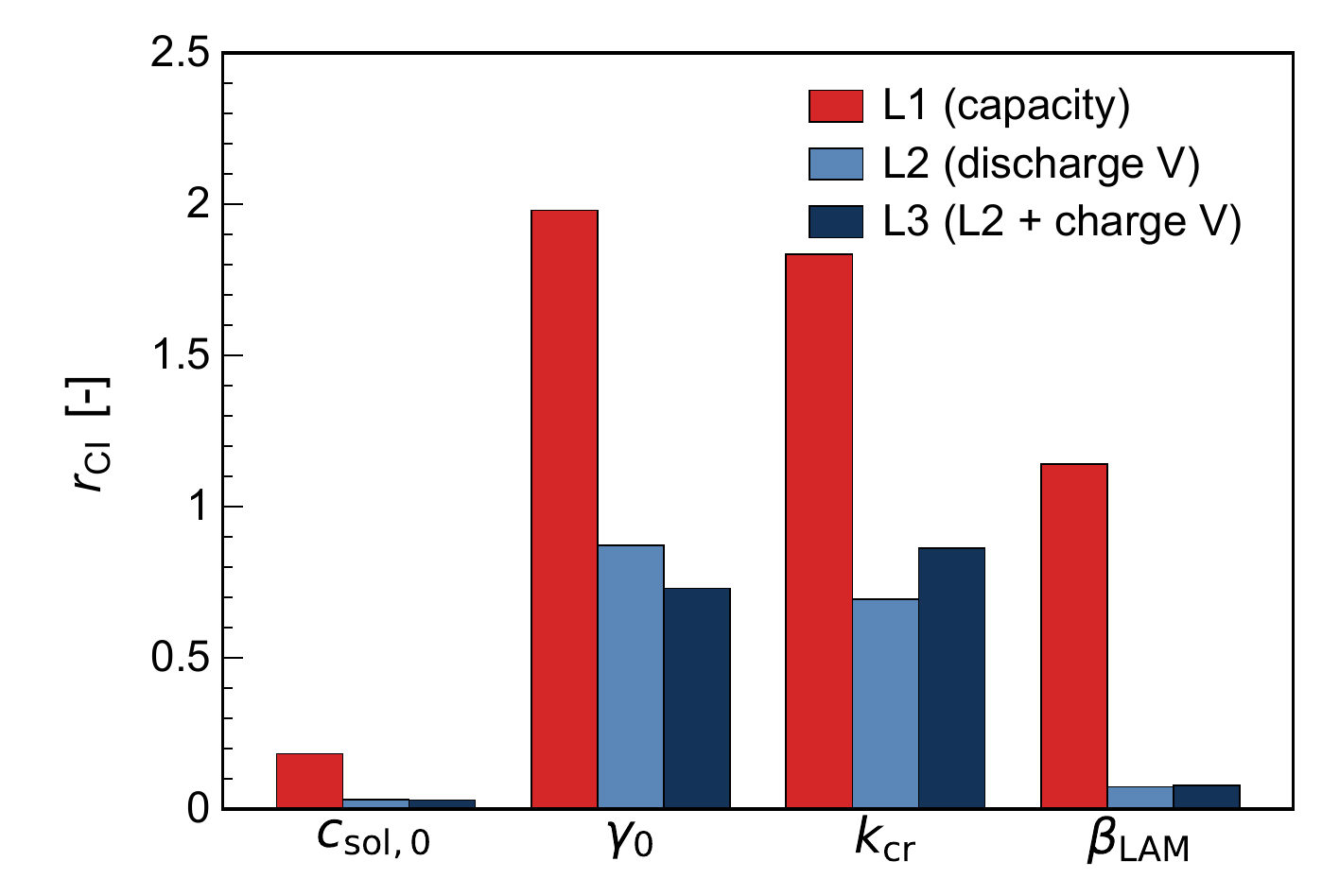}
\caption{Relative marginal $95\,\%$ credible-interval widths
$r_{\mathrm{CI}}$ for the four inferred parameters at 600 cycles and
observation configurations L1--L3, using the uncorrected \macs\ likelihood
with nominal truth $\mathbf x^\ast=0$. Each group shows the three observation configurations for one parameter.}
\label{fig:diagnosis}
\end{figure}

\subsection{Posterior bias induced by the solver discrepancy}
\label{sec:diagnosis}
\label{subsec:gap}

Capacity-trajectory accuracy does not bound the voltage discrepancy entering the inference likelihood. The remaining discrepancy can shift the inferred parameters because it has a systematic component across observations. At nominal parameters, the rms \macs--reference voltage difference on the inference grid is $0.96$\,mV at 300 cycles and $1.97$\,mV at 600 cycles, comparable to $\sigma_V=1$\,mV. At the two horizons, $81\,\%$ and $78\,\%$ of the discharge points have the same sign, and the pattern repeats across evaluations. We first place the truth at the nominal point $\mathbf x^\ast=0$, although observation noise, the prior, and finite sampling can also displace the posterior from the truth. The paired accelerated--reference comparison on the same data isolates the effect of changing the forward solver.

Figure~\ref{fig:diagnosis} compares the marginal interval widths for observation configurations L1--L3 at 600 cycles with the truth at the nominal point. The widths decrease from the prior value of approximately 1.7 to $0.03$ for $c_{\mathrm{sol},0}$ and $0.07$ for $\beta_{\lam}$ at L2 ($0.03$ and $0.08$ at L3). This contraction alone does not show that the posterior is centered on the truth. The $\beta_{\lam}$ interval excludes the truth at L2 and L3, and the L2 posterior median lies $7.6$ posterior standard deviations from the generating value.

The black and red distributions in Fig.~\ref{fig:anchor} diagnose solver-induced bias for the primary shifted-truth 600-L3 case. Using the same data, likelihood form, and prior, the reference-model posterior includes all four generating values, whereas the uncorrected accelerated posterior excludes three. For the LAM parameter $x_{\beta_{\lam}}$, the uncorrected posterior median lies 6.7 reference standard deviations below the reference median. Despite the different sampling budgets, this separation exceeds the reported Monte Carlo errors of the medians (\ref{app:conv}). Section~\ref{sec:prescription} compares the corrected posterior shown in blue with the reference result, and Table~\ref{tab:grid} reports truth inclusion for the other shifted cases.

This behavior agrees with model-discrepancy theory for calibration with a misspecified forward model, in which a persistent discrepancy is absorbed as parameter bias~\cite{kennedy2001bayesian,brynjarsdottir2014learning}. The interval width decreases with additional information, whereas the bias need not decrease~\cite{berk1966limiting,kleijn2012bernstein}, producing the offset referred to here as a \emph{bias floor}. In the nominal case, the $c_{\mathrm{sol},0}$ interval is narrow and truth-inclusive and the $\gamma_0$ and $k_{\crack}$ intervals remain broad and truth-inclusive, while the narrow $\beta_{\lam}$ interval excludes its generating value.

For a locally linear, likelihood-dominated model with a nonsingular observation information matrix, the generalized-least-squares projection approximates the parameter bias induced by $\boldsymbol\delta$~\cite{kaipio2007statistical}
\begin{equation}
\hat{\boldsymbol b}\approx
\bigl(\mathbf J^{\top}\boldsymbol\Sigma^{-1}\mathbf J\bigr)^{-1}
\mathbf J^{\top}\boldsymbol\Sigma^{-1}\boldsymbol\delta ,
\label{eq:biasproj}
\end{equation}
where $\mathbf J=\partial\mathbf y^{\acc}/\partial\mathbf x$ is the Jacobian of the accelerated model predictions on the observation grid and $\boldsymbol\Sigma$ the noise covariance. Equation~\eqref{eq:biasproj} omits prior curvature and is a local likelihood approximation, not a general posterior-bias formula along prior-dominated ridges.
For one parameter with a common signed sensitivity $s$, $n$ observations with noise standard deviation $\sigma$, and a common signed discrepancy $g$, the local bias is $b=g/s$ and the likelihood-dominated posterior standard deviation is $\sigma_{\mathrm{post}}=\sigma/(\sqrt{n}\,|s|)$. In magnitude,
\begin{equation}
\frac{|b|}{\sigma_{\mathrm{post}}}=\frac{|g|}{\sigma/\sqrt{n}} .
\label{eq:scale}
\end{equation}
The sensitivity cancels from this ratio because an aligned systematic discrepancy accumulates across observations whereas independent noise averages down, making the projected discrepancy relative to $\sigma/\sqrt{n}$ the relevant comparison. The 600-cycle L2 set contains $n=360$ discharge-voltage observations, giving a resolution scale of $\sigma_V/\sqrt{n}\approx0.05$\,mV compared with an rms discrepancy of $1.97$\,mV on the same points. In the single-parameter example of Eq.~\eqref{eq:scale}, a common signed discrepancy of $1.97$\,mV at all 360 observations would shift the estimate by approximately 37 posterior standard deviations.

The observation information matrix governs local identifiability and the mapping of discrepancy into parameter space, but it does not require the bias to concentrate along the stiffest direction~\cite{gutenkunst2007universally}. The displacement also depends on the discrepancy projected onto each observation-sensitivity direction. At 600 cycles, the uncorrected $\beta_{\lam}$ interval excludes the truth in every L2 and L3 case examined (Table~\ref{tab:grid}), with the primary 600-L3 comparison shown in Fig.~\ref{fig:anchor}. At 300 cycles, exclusions also occur in $k_{\crack}$ or $c_{\mathrm{sol},0}$. These observations describe the tested configurations rather than a universal alignment of solver bias with the most tightly constrained direction.

In the nominal 300-cycle L3 case, the largest voltage residual along the discharge curve reaches $4.2\,\sigma$ near mid-life, compared with $1.5$--$1.7\,\sigma$ at the beginning and end of the record (\ref{app:ppc}). These residuals describe how well the model fits the observed voltages~\cite{gelman1996posterior}, while the comparison with the reference posterior shows how solver error affects the inferred parameters.

\subsection{Posterior agreement and parameter recovery after correction}
\label{sec:prescription}
\label{subsec:cost}\label{subsec:boundary}

The systematic discrepancy identified in Section~\ref{subsec:gap} motivates the mean-corrected likelihood of Section~\ref{subsec:like}, with the gap updated at successive posterior estimates. In the primary 600-cycle L3 case, measuring $\mathbf g$ once at the nominal point overcorrects when the synthetic truth is shifted. The iterative mean correction of Algorithm~\ref{alg:imc} instead re-measures $\mathbf g$ at the current posterior median. The difference between the posterior median of $x_{\beta_{\lam}}$ and its generating value changes from $-0.047$ before correction to $+0.022$ after the first update and $+0.011$ after the second. The step on the strongly identified subspace $(c_{\mathrm{sol},0},\beta_{\lam})$ decreases to $\lVert\Delta\hat{\mathbf x}\rVert\approx0.012$ between iterations 1 and 2. At iteration 2, both monitored axes satisfy the componentwise stopping criterion of Algorithm~\ref{alg:imc}, and all four marginal intervals contain the generating values for this primary case.

\begin{figure}[t!]
\centering
\includegraphics[width=0.92\linewidth]{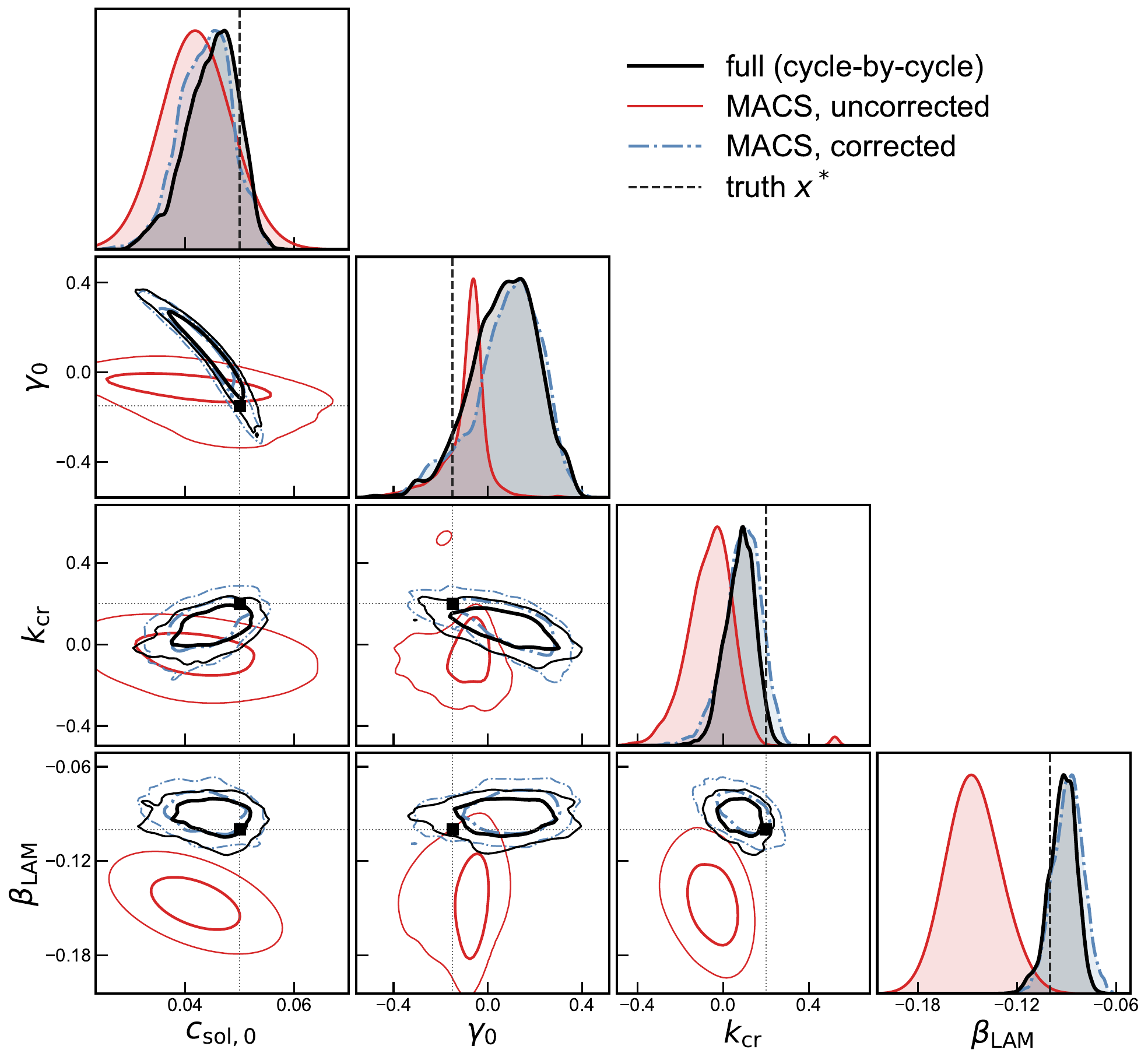}
\caption{Solver-induced posterior bias and its reduction by iterative
mean correction for the primary shifted-truth case at 600 cycles with L3
observations. Black solid curves show direct reference-model MCMC, red solid
curves show uncorrected \macs\ inference, and blue dash-dotted curves show
the corrected posterior at iteration 2, in the logarithmic coordinates
of Eq.~\eqref{eq:logcoord}. Diagonal panels show marginal densities and
off-diagonal panels show pairwise posterior contours. Dashed lines and
squares mark $\mathbf x^\ast=(+0.05,-0.15,+0.20,-0.10)$ in the order
$(c_{\mathrm{sol},0},\gamma_0,k_{\crack},\beta_{\lam})$.}
\label{fig:anchor}
\end{figure}

In Fig.~\ref{fig:anchor}, correction brings the accelerated posterior close to the reference medians on the strongly identified axes $c_{\mathrm{sol},0}$ and $\beta_{\lam}$ (Table~\ref{tab:anchor}), whereas the uncorrected median $x_{\beta_{\lam}}=-0.147$ lies outside the reference $95\,\%$ interval. The corrected pairwise distributions also reproduce the curved $\gamma_0$--$c_{\mathrm{sol},0}$ ridge. For $\gamma_0$ and $k_{\crack}$, the corrected and reference posteriors both give broad marginal intervals that include the generating values, consistent with weak identification.

The Wasserstein-1 distance compares the accelerated and reference posteriors without using the synthetic truth and decreases as $0.063\to0.023\to0.003$ for $\beta_{\lam}$ (Fig.~\ref{fig:w1}). The decrease is monotonic for three parameters, whereas the distance for $k_{\crack}$ first increases and then falls by an order of magnitude. These sampled distributions indicate posterior-level agreement for the primary case rather than only a movement toward its known truth. For $\beta_{\lam}$, the decrease exceeds the reported Monte Carlo error estimates at every step, and the final distance is $0.003$--$0.005$ in three independently initialized corrected ensembles (\ref{app:conv}). These ensembles support repeatability of the corrected result, but do not replace an independently replicated reference posterior or fully resolve the precision of the final distances and interval endpoints.

The posterior improvement illustrates the use of Bayesian approximation-error correction~\cite{arridge2006approximation,kaipio2007statistical,manzoni2016reduction} with posterior-informed updates~\cite{calvetti2018iterative,maclaren2020posterior} to concentrate reference evaluations near the inferred parameters. The pointwise construction in Section~\ref{subsec:like} corrects the measured solver discrepancy, whereas Kennedy--O'Hagan calibration infers model-form discrepancy jointly with the parameters~\cite{kennedy2001bayesian}, representing discrepancy uncertainty while allowing parameter--discrepancy confounding~\cite{brynjarsdottir2014learning}.

Across the horizon--observation grid at the primary truth and two additional truths at 600-L3, Table~\ref{tab:grid} compares truth inclusion before and after correction. The stopping criterion of Algorithm~\ref{alg:imc} is satisfied at iteration 1 for the two L1 cases and at iteration 2 otherwise. Across all eight cases, truth-excluding marginal intervals decrease from 12 to 6 out of 32. The first seven cases contribute 10 to 2 out of 28, while the third shifted truth contributes 2 to 4 out of 4. Among the first seven cases, the remaining exclusions are $c_{\mathrm{sol},0}$ and $\gamma_0$ at 300-L2, with the truth less than $10^{-3}$ in $x$ beyond the corrected boundary, a margin smaller than its reported Monte Carlo error. These finite-case counts use the truth-in indicator of Section~\ref{subsec:metrics} and are not coverage estimates.

The comparisons use a single cell parameterization and a repeated 1\,C four-step protocol with rest. The largest per-axis shifts at the three truths are approximately $1.15$, $1.04$, and $0.86$ prior standard deviations, so the tests examine a near-nominal domain rather than a broad range of aging parameters.

\begin{table}[t!]
\centering 
\caption{Truth inclusion in the marginal $95\,\%$ credible interval
before~$\to$~after correction (\incl{} = included, \excl{} = excluded)
over the horizon $\times$ observation grid at the primary truth
$\mathbf x^\ast=(+0.05,-0.15,+0.20,-0.10)$ and at a second $(-0.06,+0.12,-0.18,+0.08)$
and third $(+0.10,-0.05,+0.05,-0.15)$ shifted truth at the most
informative condition.}
\label{tab:grid}
\begin{tabular}{@{}llcccc@{}}
\toprule
Case & Truth & $c_{\mathrm{sol},0}$ & $\gamma_0$ & $k_{\crack}$ & $\beta_{\lam}$ \\
\midrule
300-L1 & primary & \incl$\,\to\,$\incl & \incl$\,\to\,$\incl & \incl$\,\to\,$\incl & \incl$\,\to\,$\incl \\
300-L2 & primary & \incl$\,\to\,$\excl & \incl$\,\to\,$\excl & \excl$\,\to\,$\incl & \incl$\,\to\,$\incl \\
300-L3 & primary & \excl$\,\to\,$\incl & \incl$\,\to\,$\incl & \excl$\,\to\,$\incl & \incl$\,\to\,$\incl \\
600-L1 & primary & \incl$\,\to\,$\incl & \incl$\,\to\,$\incl & \incl$\,\to\,$\incl & \incl$\,\to\,$\incl \\
600-L2 & primary & \excl$\,\to\,$\incl & \incl$\,\to\,$\incl & \excl$\,\to\,$\incl & \excl$\,\to\,$\incl \\
600-L3 & primary & \excl$\,\to\,$\incl & \incl$\,\to\,$\incl & \excl$\,\to\,$\incl & \excl$\,\to\,$\incl \\
600-L3 & second & \incl$\,\to\,$\incl & \incl$\,\to\,$\incl & \incl$\,\to\,$\incl & \excl$\,\to\,$\incl \\
\midrule
600-L3 & third  & \excl$\,\to\,$\excl & \incl$\,\to\,$\excl & \incl$\,\to\,$\excl & \excl$\,\to\,$\excl \\
\bottomrule
\end{tabular}
\end{table}

At the third shifted truth, which lies within one prior standard deviation of the reference point on each axis, the corrected 600-L3 posterior excludes all four generating values, compared with two before correction. The remaining parameter displacement aligns with the weakly identified $\gamma_0$--$k_{\crack}$ ridge (reported direction cosine 0.96--1.00 with the largest-variance direction of the reference posterior) and has a comparable magnitude at all three truths. This alignment describes the displacement geometry without identifying its cause. At the third truth, the $\gamma_0$ interval is $39\,\%$ and $47\,\%$ narrower than at the primary and second truths, so the residual-to-half-width ratio, defined as the median--truth distance divided by the half-width of the $95\,\%$ interval, rises to $1.71$. The $c_{\mathrm{sol},0}$ and $\beta_{\lam}$ residuals are only $-2.5\,\%$ and $+7\,\%$ in $\theta$, but their narrow intervals also exclude the truth.

After mean correction, $\boldsymbol\delta-\mathbf g$ replaces $\boldsymbol\delta$ in Eq.~\eqref{eq:biasproj}, while $\mathbf J^{\top}\boldsymbol\Sigma^{-1}\mathbf J$ approximates the local curvature of the negative log likelihood. This projection provides a possible interpretation of the residual displacement. Direct reference-posterior comparison is available only for the primary 600-L3 case, so the other truth-inclusion outcomes do not separate solver-induced error from the reference posterior's own offset. The similar posterior-median updates and predictive residuals across these cases (\ref{app:ppc}) indicate that the stopping criterion does not distinguish their truth-inclusion outcomes. Section~\ref{sec:rope} examines the corresponding capacity predictions.

Repeated accelerated sampling dominates the cost of the primary-case correction, while the two reference runs for discrepancy updates account for approximately $0.2\,\%$. The calibration costs exclude offline exponent regression, reference-posterior benchmarking, and reference propagation for prediction assessment. To reduce repeated sampling, the optimizer-assisted variant uses differential evolution~\cite{storn1997differential} to minimize the negative log posterior at the intermediate gap-update points. In this synthetic comparison, the DE variant uses two discrepancy updates and samples only the final posterior, so it does not apply the stopping criterion based on posterior-median changes relative to credible-interval widths in Algorithm~\ref{alg:imc}. The two DE optimizations cost $12\,\%$ of a sampling pass, giving scaled totals of 33 h for standard correction and 12 h for the DE-assisted variant, a ratio of approximately $2.8$ (Table~\ref{tab:cost}). Each pipeline was run once, and the final DE-assisted posterior retains truth inclusion for all four parameters in the primary case.

The wall-clock comparison in Table~\ref{tab:cost} includes differences in parallel efficiency because the accelerated and reference chains use different walker counts. The costs refer to one workstation (Intel Core i9 Raptor Lake, 24 cores/32 threads, 128\,GB, Windows~11; Python~3.10.11, NumPy~1.24.4, SciPy~1.10.1, Numba~0.67.0; 32 single-threaded worker processes), and scaled entries are identified by their measured-throughput basis. The measured per-evaluation speedup in Section~\ref{sec:macsval} therefore provides the primary performance result, while the wall-clock values remain implementation-specific and do not imply equal sampling precision. The truth-in counts in Table~\ref{tab:cost} indicate inclusion of the generating values, not agreement with the reference intervals in Table~\ref{tab:anchor}.

The small reference-evaluation budget reflects a different accuracy--cost choice from delayed-acceptance MCMC, which preserves the reference target through accurate evaluations of proposals passing a cheap first stage~\cite{christen2005approximation,cui2019stochastic}. The pointwise correction returns an approximate posterior, without a general bound on residual error or update count. Multilevel and multi-fidelity estimators provide other allocations of evaluations~\cite{giles2015multilevel,peherstorfer2018survey}, so the choice depends on the required exactness, discrepancy uncertainty, and reference-evaluation budget.

\begin{table}[t!]
\centering
\caption{End-to-end cost and marginal truth inclusion for the primary
shifted-truth case at 600 cycles with L3 observations on one workstation.
The basis column distinguishes measured costs from totals scaled using
measured throughput. ``Truth-in'' counts the four marginal $95\,\%$ credible
intervals containing the generating value.}
\label{tab:cost}
\setlength{\tabcolsep}{3.5pt}
\begin{tabular}{@{}llllc@{}}
\toprule
Pipeline & Sampling & Wall clock & Basis & Truth-in \\
\midrule
Uncorrected accelerated (short chain) & $64\times300$ & $3.7$\,h & measured             & $1/4$ \\
Uncorrected accelerated           & ref.\ budget    & $11$\,h  & scaled$^{\dagger}$    & $1/4$ \\
Iterative correction (standard)   & ref.\ budget    & $33$\,h  & scaled$^{\dagger}$    & $4/4$ \\
\quad DE-assisted                 & ref.\ budget    & $12$\,h  & scaled$^{\ddagger}$   & $4/4$ \\
Reference solver                  & $32\times1770$  & $137$\,h & measured             & $4/4$ \\
\bottomrule
\end{tabular}

\vspace{3pt}
\parbox{0.98\linewidth}{\footnotesize The reference budget is that of
the reference MCMC, $56{,}640$ model evaluations. $^{\dagger}$Scaled from the short-chain
row's measured throughput ($3.7$\,h$/19{,}200 = 0.70$\,s per evaluation);
the standard correction is three such passes plus two reference runs.
$^{\ddagger}$One pass plus two differential-evolution (DE) point-estimate
optimizations ($12\,\%$ of a pass in total, $2.47$\,h against $20.28$\,h measured on a cluster node). The common evaluation budget does
not imply equal effective sample sizes. The DE-assisted $x_{\beta_{\lam}}$
median is $-0.087$. Table~\ref{tab:anchor} gives the reference, uncorrected,
and standard-corrected marginal medians.}
\end{table}

\subsection{Predictive accuracy and practical equivalence}
\label{sec:rope}

The difference between parameter and predictive accuracy is apparent at the third shifted truth of Section~\ref{sec:prescription}, where correction halves the $\beta_{\lam}$ error and reduces the 600-cycle terminal capacity error from $5.1$\,mAh to $0.15$\,mAh when the estimates are propagated with the reference solver.

Practical equivalence is assessed retrospectively using $\mathrm{tol}_{\mathrm{pred}}=\pm3\,\%$ (Section~\ref{subsec:metrics}), corresponding to $\pm111$\,mAh at 300 cycles and $\pm108$\,mAh for the 600-cycle third shifted-truth case. This illustrative tolerance is not an end-of-life threshold or an application requirement. The terminal-capacity errors in these point-estimate comparisons are at most $5.1$\,mAh ($0.14\,\%$), so the tested estimates also satisfy the criterion for tolerances above $0.15\,\%$.

State of health (SOH) varies little along the $\gamma_0$--$k_{\crack}$ ridge and responds more strongly to changes in $c_{\mathrm{sol},0}$ and $\beta_{\lam}$ (Fig.~\ref{fig:rope}). Cycle 300 lies within the 600-cycle calibration window of the primary L3 case. At this cycle, reference-solver propagation of 300 draws from the reference posterior gives a $95\,\%$ interval of $[-0.4,0.0]$\,mAh for the capacity error relative to the generating trajectory. Including observation noise gives a predictive interval for a capacity measurement at cycle 300 with a half-width of about $9.8$\,mAh.

At the same evaluation horizon, reference propagation of 300 samples from a short uncorrected accelerated chain (64 walkers, 300 steps) gives capacity errors below $3.4$\,mAh even though three parameter intervals exclude the truth. The $95\,\%$ capacity interval is $[+2.4,+3.2]$\,mAh, centered at $+2.8$\,mAh compared with $-0.2$\,mAh for the reference posterior. This offset is below the $5$\,mAh noise scale, although its sampling uncertainty remains unquantified. A prediction-only check would therefore miss the improved primary-case parameter agreement after correction.

\begin{figure}[t!]
\centering
\includegraphics[width=\linewidth]{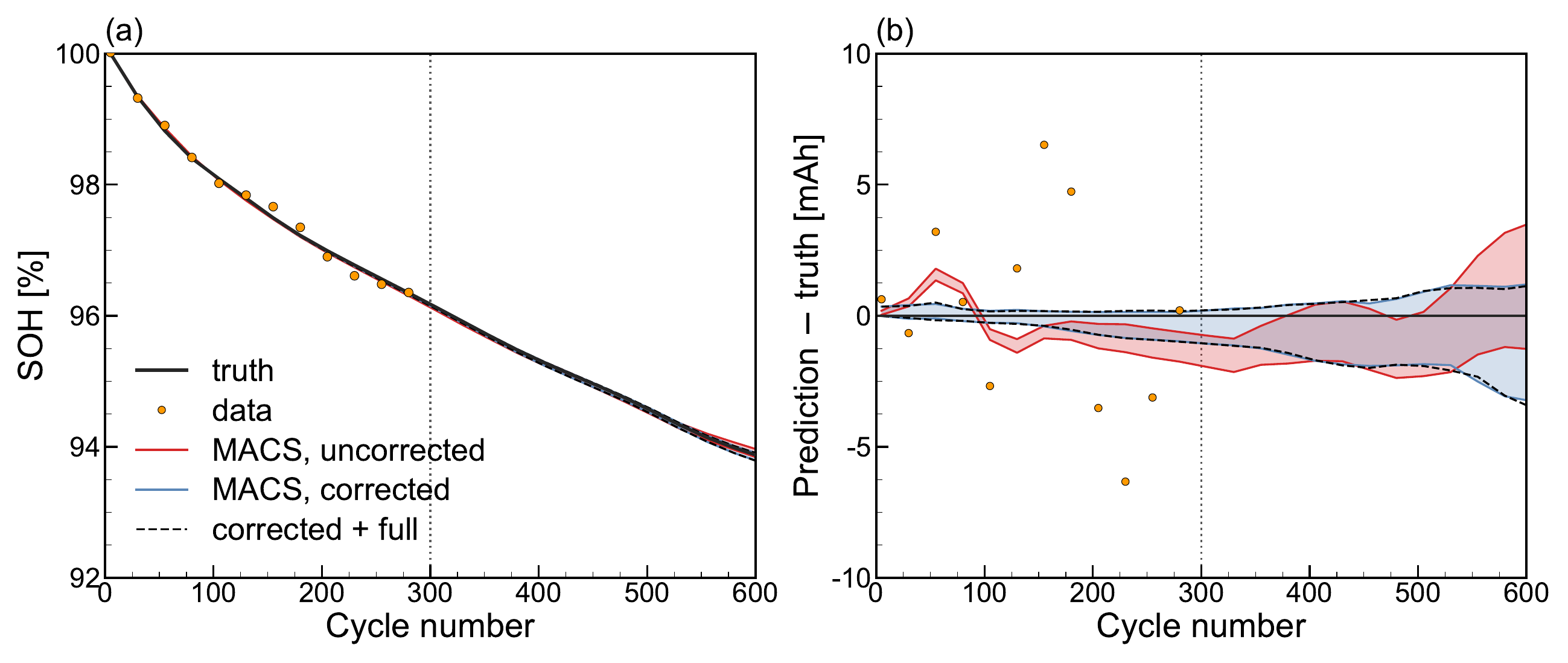}
\caption{Synthetic L3 calibration over cycles 1--300 at the primary
shifted truth and forecast to cycle 600. \textbf{(a)} SOH trajectories:
generating trajectory (black solid), synthetic capacity observations (orange),
and pointwise $95\,\%$ bands of 200 posterior samples for the uncorrected
(red) and corrected (blue) posteriors propagated with \macs\ and the corrected
posterior propagated with the reference solver (black dashed). The vertical dotted
line separates calibration from the withheld forecast interval. The blue prediction includes the reference-minus-\macs\ discrepancy evaluated at the corrected-posterior median over the forecast interval. SOH is normalized by the generating cycle-5 capacity (3.84\,Ah), the capacity observations are not fitted, and the bands omit observation noise.
\textbf{(b)} Prediction minus the generating trajectory in mAh. The vertical axis extends from $-2\sigma_Q$ to $+2\sigma_Q$ ($\pm10$\,mAh).}
\label{fig:forecast}
\end{figure}

Figure~\ref{fig:forecast} tests temporal extrapolation under the repeated-cycle synthetic protocol by restricting calibration to the first 300 L3 cycles. Reference propagation of 200 corrected-posterior samples to cycle 600 gives a median terminal SOH error of $-0.033$ percentage points ($-1.3$\,mAh), while accelerated propagation with a gap measured by one reference run at the posterior median over the forecast interval gives $-0.030$ percentage points.

\subsection{Application to LG M50T cycling data}
\label{subsec:lg-validation}

We apply the calibration procedure to the public cycling record of LG M50T cell D from Experiment 5 of Kirkaldy et al.~\cite{kirkaldy2024lithium}, who identify this cell type as the one characterized by Chen et al.~\cite{chen2020development} (Section~\ref{sec:model}). Each aging cycle consists of a 1\,C ($5$\,A) discharge to $2.5$\,V and a $0.3$\,C constant-current charge to $4.2$\,V with a constant-voltage hold to $50$\,mA, without rest. A reference performance test (RPT) interrupts the cycling every 78 cycles. The simulations omit the RPT and idle periods from the aging trajectory, restoring the aging state after each diagnostic discharge (\ref{app:lg-data}). The simulations use the time-weighted mean of the measured cell temperature, $28.5\,^\circ$C, during cycling and $25\,^\circ$C for the RPT.

\begin{figure*}[t!]
\centering
\includegraphics[width=0.9\linewidth]{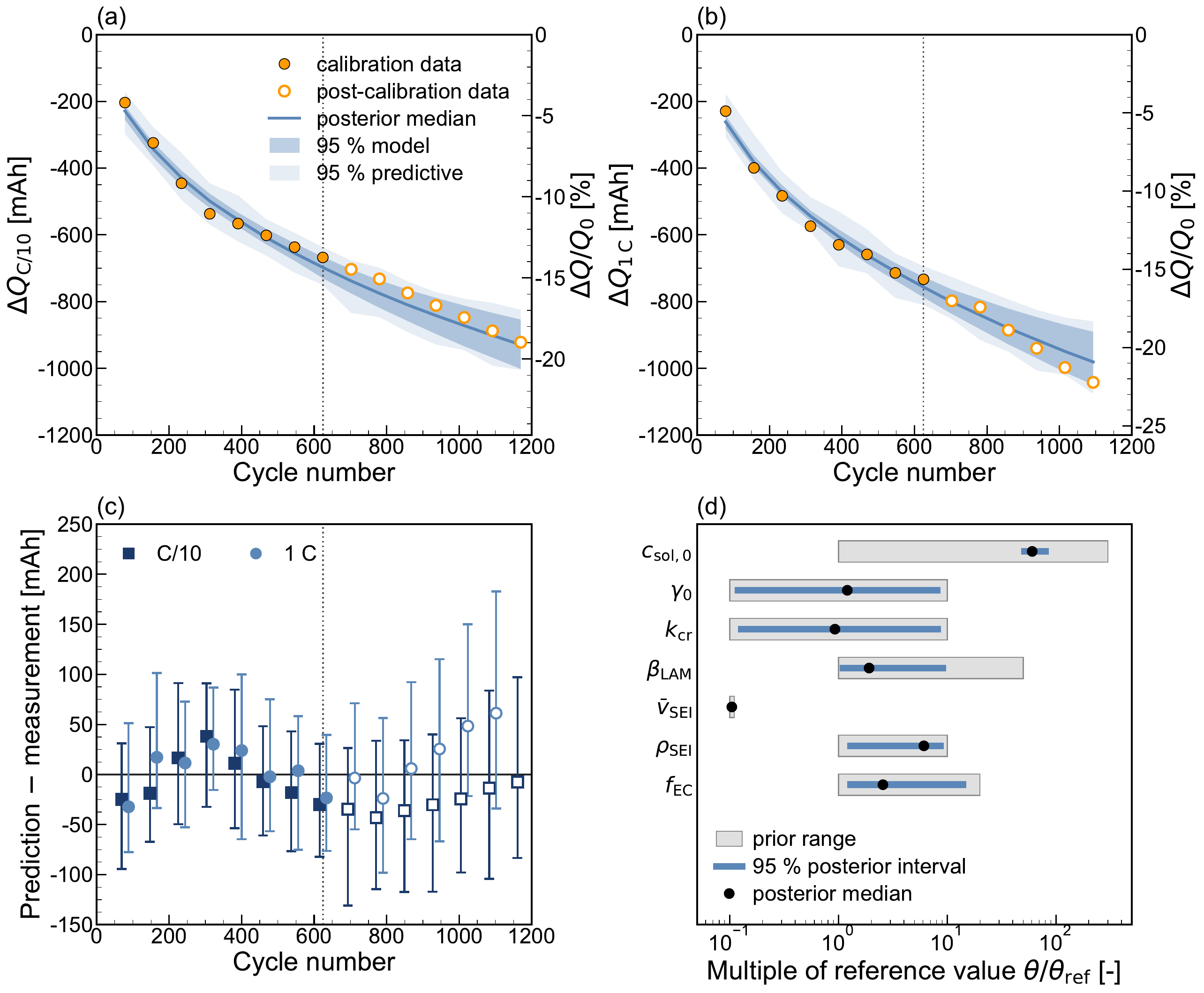}
\caption{Retrospective temporal-split assessment of the Experiment~5 record of LG M50T cell D~\cite{kirkaldy2024lithium}. The later observations are excluded from the calibration likelihood, but the model settings and prior ranges were selected with the full record in view. \textbf{(a, b)} Signed capacity change, $\Delta Q=Q_k-Q_0$, from the C/10 capacity at RPT~0 in (a) and the 1\,C capacity at cycle~1 in (b). Filled and open symbols denote measurements within and after the calibration window (dotted line). The bands around the posterior median show $95\,\%$ model (dark) and predictive (light) intervals. The right-hand axes express $\Delta Q$ as a percentage of the measured baseline capacity ($4.86$ and $4.69$\,Ah, respectively). \textbf{(c)} Predicted minus measured $\Delta Q$ with $95\,\%$ predictive intervals. A negative residual indicates that the model overpredicts capacity loss. \textbf{(d)} Posterior medians and $95\,\%$ intervals as multiples of the reference values $\theta^{\mathrm{ref}}$.}
\label{fig:lg_validation}
\end{figure*}

The observations are two capacity-loss series (Fig.~\ref{fig:lg_validation}(a) and (b)): the C/10 RPT capacity relative to the initial RPT (RPT 0), and the 1\,C capacity of the first cycle after each RPT relative to cycle 1. The likelihood uses the first eight RPT intervals, with C/10 observations at cycles $78k$ and 1\,C observations at cycles $78k+1$ for $k=1,\dots,8$ (\ref{app:lg-data}). The later observations, extending to cycle 1170, enter neither the likelihood nor the calibration-window discrepancy updates. Because the model settings and prior ranges were selected with the full record in view, this application is a retrospective temporal-split assessment of one cell rather than an independent held-out validation.

Three model settings differ from Section~\ref{sec:model} for this cell (\ref{app:lg}): the crack-surface SEI film is bounded by half the initial crack width, a discharge ends when the electrolyte concentration reaches zero, and solvent-diffusion SEI growth slows as the electrolyte solvent is consumed~\cite{li2022modelling}. The inferred set adds the SEI film resistivity $\rho_{\sei}$, the solvent-inventory factor $f_{\mathrm{EC}}$ of this feedback, and the SEI molar volume $\bar v_{\sei}$, sampled within a narrow range near that of LiF (\ref{app:lg-model}), to the four parameters of Table~\ref{tab:aset}. The degradation parameters of the synthetic study were not calibrated to this cell, and degradation rates differ between cells; here these reference values underestimate the measured fade by about a factor of 20. The prior ranges are therefore wide log-uniform intervals located by preliminary deterministic fits to the cycling record (\ref{app:lg-like}).

The noise level of each series is marginalized with a Jeffreys prior. With its anchor cycles placed on the observed cycles, \macs\ is reported to resolve 66 cycles over the calibration horizon. At the optimum of the uncorrected posterior, its gap from the reference solver is $15$ and $11$\,mAh rms for the C/10 and 1\,C series. This gap is below the inferred noise level but comparable to $\sigma/\sqrt{n}\approx10$\,mAh for eight observations (Eq.~\eqref{eq:scale}), so the optimizer-assisted correction of Section~\ref{subsec:cost} is applied with two discrepancy updates. \ref{app:lg-mcmc} details posterior sampling and prediction.

Figure~\ref{fig:lg_validation}(d) compares the marginal posteriors with the prior ranges. The SEI solvent concentration $c_{\mathrm{sol},0}$ is constrained to $60\times$ its reference value ($95\,\%$ interval $48$--$86\times$), a tenth of its logarithmic prior range; here and in Table~\ref{tab:lgprior}, the reference values are the literature values of Table~\ref{tab:aset} and \ref{app:lg-model}, and 1 for $f_{\mathrm{EC}}$. With $D_{\mathrm{sol}}$ fixed, the inferred $c_{\mathrm{sol},0}$ determines the product $c_{\mathrm{sol},0}D_{\mathrm{sol}}$ in the SEI growth law. The interval of $\beta_{\lam}$ covers about $60\,\%$ of its logarithmic prior range, whereas those of $\rho_{\sei}$ and $f_{\mathrm{EC}}$ cover more than $80\,\%$, and $\gamma_0$ and $k_{\crack}$ remain prior-dominated, as in the synthetic cases. The posterior noise levels are 29 and 28\,mAh for the C/10 and 1\,C series.

A calibration with the 1\,C series alone, the counterpart of the synthetic L1 configuration, gives $c_{\mathrm{sol},0}=59\times$ ($45$--$86\times$) and $\beta_{\lam}=2.2\times$, consistent with the two-series posterior. Without the C/10 series, the median of $\rho_{\sei}$ decreases from $6.1\times$ to $2.6\times$, but the corresponding $95\,\%$ intervals, $[1.2,9.3]\times$ and $[1.0,9.5]\times$, overlap broadly (Table~\ref{tab:lgprior}). The C/10 capacity loss, which this calibration does not use, is then predicted $65$--$84$\,mAh larger than measured beyond the calibration window. The additional low-rate observations therefore constrain predictions across discharge rates, while the broad resistivity intervals limit mechanistic interpretation of the median shift. These estimates characterize a calibrated effective model rather than recovered physical parameter values.

Figures~\ref{fig:lg_validation}(a)--(c) show predictions from 100 posterior draws propagated with the reference solver. Within the calibration window, the posterior median reproduces both series with rms errors ($22.7$\,mAh for C/10 and $21.0$\,mAh for 1\,C) below the inferred noise levels. Beyond the window, the prediction-minus-measurement error of the C/10 series stays negative at all seven later RPTs, between $-43$ and $-8$\,mAh (rms $29.6$\,mAh), whereas the 1\,C error changes sign and grows toward the end of the record, from $-24$ to $+61$\,mAh (rms $35.0$\,mAh). The $95\,\%$ predictive intervals include the inferred noise and contain all measurements in both series. Propagation with \macs, corrected by one reference run at the posterior median, shifts these median predictions by less than $9$\,mAh.

\section{Conclusions}
\label{sec:conclusions}

We developed a mechanism-aware cycle-skipping solver with discrepancy correction for Bayesian calibration of an SPMe with six coupled degradation processes. The solver matches reduced evolution operators to the slow degradation laws and uses periodically resolved anchor cycles to update local rates. The reduced LAM law accounts for the acceleration of material loss as the active-material fraction decreases, while electrode rebalancing and lithium-inventory corrections adjust the reused concentration profiles to the extrapolated aging state. Analysis on the likelihood observation grid showed that accurate capacity trajectories can coexist with a solver discrepancy that shifts the inferred parameters. We then applied iterative mean correction to update the reference-minus-\macs\ discrepancy at posterior representatives and improve local agreement with reference-model inference. The correction retains the prescribed observation covariance and introduces no additional inferred parameters.

Across the nominal block-size sweep, capacity errors at resolved cycles remained below $0.2\,\%$, with per-evaluation speedups of $4.1$--$15.1\times$. In the primary synthetic case, two additional reference evaluations shifted the posterior median of the LAM parameter in logarithmic coordinates, $x_{\beta_{\lam}}$, from $-0.147$ to $-0.089$, close to the reference-posterior median of $-0.092$. The corresponding Wasserstein-1 distance decreased from $0.063$ to $0.003$, showing improved agreement in the posterior distribution as well as its central estimate. The corrected posterior also approached the reference median for the effective SEI growth parameter, while the weakly identified dead-lithium and crack-growth parameters retained broad marginal distributions. All four marginal $95\,\%$ credible intervals included the generating values after correction in this primary case, compared with only one before correction. Parameter recovery nevertheless remained case-dependent in the synthetic tests, with residual offsets persisting after correction.

The predictive comparisons showed that substantial parameter offsets can coexist with small capacity errors, so agreement in capacity alone is insufficient to assess parameter recovery. For the LG M50T cell, capacity-loss measurements at two discharge rates provided more information about the effective SEI growth parameter than about the dead-lithium conversion and crack-growth parameters. Further assessment of parameter-dependent solver discrepancy and observation sensitivity is needed to clarify the remaining limitations in parameter recovery, alongside evaluation under variable-load operation.

\section*{Data and code availability}
\begingroup\setlength{\emergencystretch}{2em}The LG M50T cycling data are publicly available from Kirkaldy et al.~\cite{kirkaldy2024lithium} on Zenodo (doi:10.5281/zenodo.10637534). The simulation data and code are available from the corresponding author upon reasonable request.\par\endgroup

\section*{CRediT authorship contribution statement}
\textbf{Kyeongeun Cho:} Conceptualization, Methodology, Software, Validation, Formal analysis, Investigation, Visualization, Writing -- original draft. \textbf{Kyunghyun Kim:} Software, Writing -- review \& editing. \textbf{Jung-Il Choi:} Conceptualization, Supervision, Funding acquisition, Project administration, Writing -- review \& editing.

\section*{Declaration of competing interest}
The authors declare that they have no known competing financial interests or personal relationships that could have appeared to influence the work reported in this paper.

\section*{Acknowledgements}
\begingroup\setlength{\emergencystretch}{1em}This work was supported by the AI+S\&T Innovation Technology Development Program through the National Research Foundation of Korea (NRF), funded by the Ministry of Science and ICT (MSIT) (Grant No. RS-2026-25541157). Additional support was provided by a grant from the Korea Institute for Advancement of Technology (KIAT) under the HRD Program for Industrial Innovation (Grant No. RS-2024-00420590), funded by the Ministry of Trade, Industry and Energy (MOTIE, Korea).\par\endgroup

\section*{Declaration of generative AI and AI-assisted technologies in the manuscript preparation process}
During the preparation of this work, the authors used Claude (Anthropic) and Codex (OpenAI) to improve language and readability. The authors reviewed and edited all AI-assisted text and take full responsibility for the content of the publication.

\appendix
\makeatletter
\@addtoreset{figure}{section}
\@addtoreset{table}{section}
\let\accpi@appendix@seccntformat\@seccntformat
\def\@seccntformat#1{%
  \ifstrequal{#1}{subsection}
    {\Alph{section}.\arabic{subsection}\@seccntDot\hskip 0.5em}
    {\ifstrequal{#1}{subsubsection}
      {\Alph{section}.\arabic{subsection}.\arabic{subsubsection}\@seccntDot\hskip 0.5em}
      {\accpi@appendix@seccntformat{#1}}}}
\makeatother

\section{Scaling analysis and exponent regression for the reduced LAM law}
\label{app:lamlaw}

\subsection{Origin of the functional form}
\label{app:lamlaw-scaling}

The functional form of the reduced LAM law, Eq.~\eqref{eq:lamlaw}, follows from a scaling analysis of the microscopic loss-of-active-material law in four steps. The microscopic law is a power law in stress, $\dot\varepsilon_{s,i}=-\beta_{\lam}(\sigma_{h,i}/\sigma_{c,i})^{m_{\lam}}$ (Eq.~\eqref{eq:lam}).

\begin{enumerate}
\item \emph{Stress--concentration} (exact~\cite{ai2020electrochemical}). The tangential surface stress is
proportional to the intra-particle mean-to-surface concentration difference,
\begin{equation}
\sigma_{t,i}=\frac{\Omega_i E_i}{3(1-\nu_i)}
\bigl(\bar c_{s,i}-c_{s,i}^{\mathrm{surf}}\bigr),
\end{equation}
with $\bar c_{s,i}$ the volume-averaged and $c_{s,i}^{\mathrm{surf}}$ the
surface concentration.
\item \emph{Concentration difference--flux} (quasi-steady approximation).
For quasi-steady spherical diffusion the surface concentration gradient
scales with the surface molar flux $j/F$,
$\bar c_{s,i}-c_{s,i}^{\mathrm{surf}}\sim (j/F)\,R_{s,i}/D_{s,i}^{\mathrm{eff}}$.
\item \emph{Flux--discharge capacity} (approximation). The local current density is
$j=I_{\mathrm{local}}/a_i$, whereas the per-cycle loss
\[
\frac{d\varepsilon_{s,i}}{dN}
=-\int_{\mathrm{cycle}}\beta_{\lam}
\left(\frac{\sigma_{h,i}}{\sigma_{c,i}}\right)^{m_{\lam}}dt
\]
is a time integral of the stress history over the cycle. We represent
that history by the cycle discharge capacity $Q$, the coarsest step of
the argument.
\item \emph{Surface area--fraction} (geometric). For spherical particles
$a_i\propto\varepsilon_{s,i}$, hence $j\sim Q/\varepsilon_{s,i}$.
\end{enumerate}

Combining the four steps gives $\sigma_{h,i}\sim Q/\varepsilon_{s,i}$, which yields the two-variable power law $d\varepsilon_{s,i}/dN\allowbreak\sim-\varepsilon_{s,i}^{-a}Q^{\,b}$ in Eq.~\eqref{eq:lamlaw} upon substitution into the microscopic law. This argument motivates the functional form but does not determine the exponents because steps 2 and 3 replace the stress history by the scalar capacity $Q$. The effective exponents are therefore estimated from reference trajectories in \ref{app:lamlaw-regression}, while the simulation continues to resolve intra-particle diffusion on a radial finite-volume grid. The quasi-steady approximations apply only to the scaling argument, not to the resolved diffusion calculation.

\subsection{Exponent regression}
\label{app:lamlaw-regression}

The exponents are obtained by regressing the per-cycle loss of reference-solver trajectories in logarithmic form,
\begin{equation}
\ln\!\left(-\Delta\varepsilon_{s,i}/\Delta N\right)
= -a\,\ln\varepsilon_{s,i} + b\,\ln Q + \mathrm{const},
\end{equation}
which is the standard linearization of a power law. A regression on $\varepsilon_{s,i}$ alone confounds the evolution of $Q(N)$ with the exponent and produces case-dependent values, whereas including $Q$ collapses these values to a common pair. An added $l_{\sei}$ regressor has a coefficient close to zero, indicating that SEI thickness enters this reduced relation primarily through $Q$.

\begin{figure}[t!]
\centering
\includegraphics[width=\linewidth]{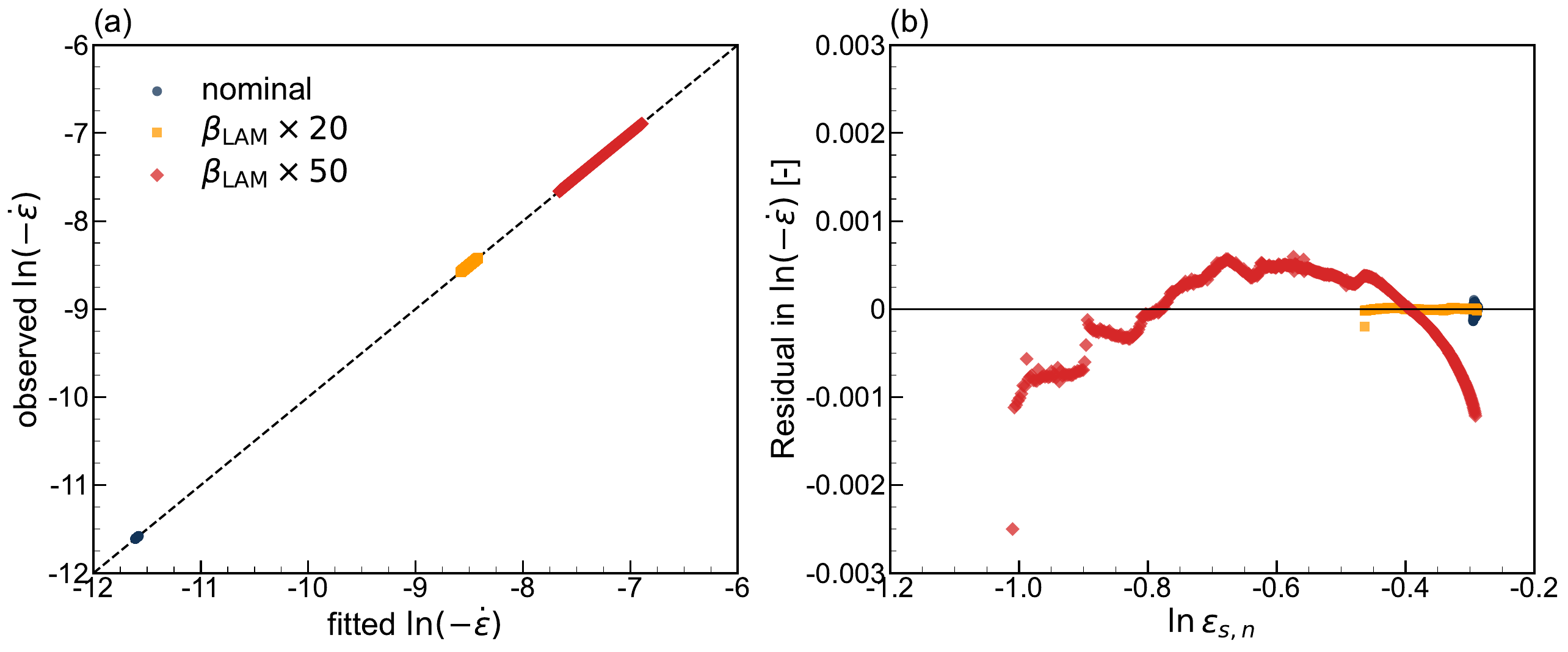}
\caption{Exponent regression of the reduced LAM law on with-rest reference
trajectories for the nominal case and $\beta_{\lam}\!\times\!20$ and
$\times50$. \textbf{(a)} Fitted against the observed per-cycle loss
$\ln(-\dot\varepsilon)$ (dashed line: identity). \textbf{(b)} In-sample fit residuals.}
\label{fig:lamlawreg}
\end{figure}

Separate fits to the 595 per-cycle points of the 600-cycle reference trajectories for the nominal case and $\beta_{\lam}\times20$ and $\times50$ give mean exponents $(a,b)=(1.71\pm0.04,\,0.76\pm0.02)$, where $\pm$ denotes the standard deviation across the three cases. The smallest $R^2$ is $0.99996$, and the in-sample residuals stay below $2.5\times10^{-3}$ (Fig.~\ref{fig:lamlawreg}). These residuals measure the fit only; the accelerated-solver verification in Section~\ref{sec:macsval} tests the law with the rounded exponents $(a,b)=(1.7,\,0.75)$, which are used in the inference calculations, on parameter sets outside the fit. The $\varepsilon$-only apparent exponent ranges from $-3.9$ to $+1.1$ across these cases, confirming the aliasing with $Q$.

Additional reference runs with $D_{\mathrm{sol}}$ and $\gamma_0$ at the $\pm2\sigma$ edges of the tested prior box give $a=1.51$--$1.71$ and $b=0.74$--$0.75$, so the exponents change little along the SEI and plating axes within this box. Application to a new cell model or cycling protocol requires reassessment of the reduced model, either by refitting the exponents or by evaluating the solver discrepancy under the intended conditions, as described in Section~\ref{subsec:lamlaw}. The LG application retains the fitted exponents and evaluates the discrepancy at the calibration update points and at the posterior median over the prediction horizon (\ref{app:lg-like} and \ref{app:lg-mcmc}).

\subsection{Truncation order of the block advance}
\label{app:lamlaw-trunc}

The skip block integrates each reduced slow-state law over $N_{\mathrm{skip}}$ cycles while holding the prefactor $K$ in Eq.~\eqref{eq:K}, the linear capacity model $Q(N)$, and the inventory-balance coefficients fixed at values estimated from the resolved warm-up cycles. Cycle-wise integration captures the self-acceleration of the active-material fractions but does not refresh the slow drift of these coefficients. Let $\psi(N)=d\varepsilon_{s,i}/dN$ denote the exact per-cycle rate and $\hat\psi(N)$ its reduced approximation. For smooth rates near the block start, define $e_{0,i}=\psi(0)-\hat\psi(0)$ and $r_{s,i}=\psi'(0)-\hat\psi'(0)$ to obtain the formal local block-error expansion
\begin{equation}
\Delta\varepsilon_{s,i}^{\,\mathrm{err}}
=\int_{0}^{N_{\mathrm{skip}}}\!\bigl[\psi(N)-\hat\psi(N)\bigr]\,dN
\;=\;e_{0,i}N_{\mathrm{skip}}+\tfrac12\,r_{s,i}N_{\mathrm{skip}}^{2}
+O(N_{\mathrm{skip}}^{3}).
\label{eq:trunc}
\end{equation}
The quadratic leading term requires the initial rate mismatch $e_{0,i}$ to vanish. Under this matching condition and stable accumulation, summing the local errors over a fixed horizon formally gives a global $O(N_{\mathrm{skip}})$ contribution. Without matching, the first term can produce a persistent model-reduction error. At the inference block length, the reduced rate after fitting $K$ is within $1.7\,\%$ of the reference rate at each block start except the short first block, so the linear term is retained. This expansion does not prove consistency as the integer skip length approaches one or a convergence order for the complete injection--anchor scheme. In the nominal sweep, the capacity error rises from $0.06\,\%$ for the 25-cycle round to $0.14\,\%$ for the 50-cycle round and then remains near $0.13$--$0.14\,\%$ for longer rounds (Fig.~\ref{fig:macsval}). This nonmonotonic sweep is discussed in Section~\ref{sec:macsval}. Even its shortest block skips cycles and injects states, so it does not approach a vanishing-truncation limit.

\FloatBarrier
\section{Electrode concentration profile rescaling}
\label{app:inject}

\subsection{Shape: SEI-detrended, LAM-regressed rebalancing}
\label{app:inject-shape}

At each injection, the solid-phase profiles $c_{s,i}$ from the last resolved cycle are rescaled to satisfy Eq.~\eqref{eq:inject}, combining an electrode-specific mean-concentration prediction $\bar c_i^{\mathrm{pred}}$ with the target inventory $n_{\mathrm{target}}$. Loss of active material shifts the charge-termination stoichiometry and the electrode mean concentrations, and the correction separates this drift into analytic SEI-consumption and LAM-rebalancing contributions. The cumulative SEI-consumed lithium per unit area follows from the analytic thickness $l_{\sei}(t)$ in Eq.~\eqref{eq:sei},
\begin{equation}
N_{\sei}(t)=\sum_i \frac{L_n\,a_n^{(i)}\,\Delta l_{\sei}^{(i)}}{\bar v_{\sei}},
\qquad a_n=\frac{3\varepsilon_{s,n}}{R_{s,n}},
\end{equation}
with $a_n$ the specific surface area and $\bar v_{\sei}$ the SEI molar volume. The sum runs over consecutive resolved cycles $i$, $\Delta l_{\sei}^{(i)}=l_{\sei}(t_i)-l_{\sei}(t_{i-1})$ spans any skipped cycles between them, and $a_n^{(i)}$ uses $\varepsilon_{s,n}$ at $t_i$. The sum covers SEI on the particle surface only. A lithium loss $N_{\sei}$ is shared between the electrodes at fixed cell voltage: differentiating $V=U_p(\bar c_p)-U_n(\bar c_n)$ at constant $V$ gives $d\bar c_p/d\bar c_n=U_n'/U_p'\equiv \kappa$, and lithium conservation $N_{\sei}=-(\varepsilon_{s,n} L_n\,d\bar c_n+\varepsilon_{s,p} L_p\,d\bar c_p)$ then yields the SEI-induced concentration shift
\begin{equation}
S(t)=\frac{N_{\sei}(t)}{\varepsilon_{s,n} L_n+\varepsilon_{s,p} L_p\,\kappa},
\qquad \kappa=\frac{U_n'(\bar c_n)}{U_p'(\bar c_p)}.
\end{equation}
The open-circuit-potential slope ratio $\kappa$ therefore weights the positive-electrode response to lithium loss~\cite{mohtat2020differential}. Adding $S$ to the measured $\bar c$ removes the modeled SEI drift. The remaining LAM-dependent component is regressed against $\varepsilon_{s,n}$,
\begin{equation}
\bar c_i+\mathrm{fac}_i\,S \;\sim\; p_i+q_i\,\varepsilon_{s,n},
\qquad \mathrm{fac}_i=\{1,\kappa\}\ \text{for}\ i\in\{n,p\}.
\end{equation}
At the injection fraction $\varepsilon_{s,n}^{\mathrm{inj}}$, $\bar c_i^{\mathrm{pred}}=(p_i+q_i\varepsilon_{s,n}^{\mathrm{inj}}) -\mathrm{fac}_i\,S_{\mathrm{inj}}$. The per-electrode rescaling ratio $r_i=\bar c_i^{\mathrm{pred}}/\bar c_i^{\mathrm{last}}$ is clipped to $[0.9,1.1]$.

\subsection{Lithium inventory normalization}
\label{app:inject-norm}

Between consecutive resolved cycles, the particle inventory $n=\varepsilon_{s,n} L_n\bar c_n+\varepsilon_{s,p} L_p\bar c_p$ changes by $\Delta n$. The lithium inventory balance attributes this change to analytic SEI consumption $\Delta N_{\sei}$, the plated and dead-lithium pool $\Delta G=L_n\,\Delta(\bar c_{\pl}+\bar c_{\dl})$, and the nominal LAM term $W=L_n\bar c_n(\varepsilon_{s,n}^{\mathrm{old}}-\varepsilon_{s,n}^{\mathrm{new}})+L_p\bar c_p(\varepsilon_{s,p}^{\mathrm{old}}-\varepsilon_{s,p}^{\mathrm{new}})\ge0$, with $\bar c_i$ the mean of the two cycles. The inventory terms $n$, $N_{\sei}$, $G$, and $W$ have units of mol\,m$^{-2}$, whereas the detrending shift $S$ has units of mol\,m$^{-3}$. Effective coefficients account for the difference between these nominal balance terms and the lithium moved by the resolved model. Least-squares fitting of Eq.~\eqref{eq:ledger} over the most recent resolved-cycle pairs estimates the coefficients using a window of at least six pairs. A full-history average increases the extreme-case error because $\gamma_{\lam}$ changes as the electrode depletes. A balance with $\gamma_G=\gamma_{\lam}=1$ produces a $+13.7\,\%$ conservation error at $50\times$ the nominal LAM prefactor. At injection, the target inventory is
\begin{equation}
n_{\mathrm{target}}=n_{\mathrm{last\,real}}-\Delta N_{\sei,\mathrm{gap}}
-\gamma_G\,\Delta G_{\mathrm{gap}}-\gamma_{\lam}\,W_{\mathrm{gap}},
\end{equation}
with the gap plating pool obtained from a $\sqrt{t}$-affine fit ($p+q\sqrt{t}+rt$) of the measured history. In the gap terms, $\bar c_i$ is the mean of the last resolved and the predicted value, and an electrode's LAM term is set to zero if its fraction does not decrease. The common normalization factor $f=n_{\mathrm{target}}/n_{\mathrm{pred}}$ (clipped to $[0.95,1.05]$) scales both electrodes, giving the combined injection update $c_{s,i}\leftarrow r_i\,f\,c_{s,i}$. The unbounded update satisfies the target-inventory identity, but clipping can leave a residual. Figure~\ref{fig:ablation} compares variants with and without the reduced LAM law and lithium inventory balance using the same block length and resolved cycles (Section~\ref{subsec:bench}).

\subsection{Extrapolation bounds and block-size control}
\label{app:inject-clips}

Seven extrapolation and injection quantities have fixed numerical bounds, and the block-size controller halves the skip length after a failed anchor (Table~\ref{tab:clips}). These bounds limit pathological linear, square-root, or least-squares extrapolations. In the nominal and $2\sigma$-corner forward runs and in 40 posterior draws evaluated as in the likelihood, the bounds on $r_i$, $G_{\mathrm{inj}}$, $\gamma_{\lam}$, and $f$ never activate. The bound on $\gamma_G$ holds small negative fits at zero, the bound on $\kappa$ acts where the graphite potential is nearly flat, and the bound on $Q_c$ acts almost exclusively in the first two rounds. Changing the bounds on $\kappa$ (0.01--0.2) and $Q_c$ ($0.1$--$0.5\,Q_{\mathrm{last}}$) changes the likelihood observables by at most $0.006\,\%$ in capacity and $0.03$\,mV in voltage. Block shortening under the extrapolation admissibility and monotonicity criteria occurs only in the first two rounds and identically in every run, and the anchor-failure halving never activates, so the resolved-cycle schedule is fixed.

\begin{table}[t!]
\centering
\small
\caption{Bounds on extrapolated states and injection factors, and the block-size reduction rule (halving on a failed anchor).}
\label{tab:clips}
\begin{tabular}{@{}lll@{}}
\toprule
Symbol & Band & Role\\
\midrule
$Q_c$            & $[0.3,1.2]\,Q_{\text{last}}$ & block capacity in LAM integrand\\
$\kappa$              & $[0.05,20]$                 & OCP-slope (slippage) weight\\
$r_i$            & $[0.9,1.1]$                 & per-electrode shape rescale\\
$G_{\text{inj}}$ & $[0.8,1.6]\,G_{\text{last}}$ & plated-pool $\sqrt t$ extrapolant\\
$\gamma_G$       & $[0.0,1.5]$                 & plated-Li coupling\\
$\gamma_{\lam}$  & $[0.2,1.2]$                 & LAM coupling\\
$f$              & $[0.95,1.05]$               & inventory normalization\\
$N_{\mathrm{skip}}$& $\to\max(3,N_{\mathrm{skip}}/2)$            & anchor-fail block halving\\
\bottomrule
\end{tabular}
\end{table}

\FloatBarrier
\section{Global sensitivity analysis}
\label{app:gsa}

A variance-based global sensitivity analysis examines the ten-parameter degradation set comprising the four inferred parameters and $m_{\lam}$, $\sigma_{c,n}$, $\sigma_{c,p}$, $k_{\pl}$, $D_{\mathrm{sol}}$, and $m_{\crack}$. A Saltelli design~\cite{saltelli2010variance} with 256 base samples requires 3072 accelerated 600-cycle simulations, with rate parameters spanning the $2\sigma$ prior range of $\pm0.348$ in $x=\log_{10}(\theta/\theta^{\mathrm{ref}})$ and exponents spanning $\pm0.10$. The recorded outputs comprise SOH at 150, 300, and 600 cycles as well as $l_{\sei}$, $\varepsilon_{s,n}$, and $\bar c_{\pl}$ at 600 cycles.

Runs without a 600-cycle result (170 of 3072) are excluded, SOH values outside $40$--$100\,\%$ and $\bar c_{\pl}$ values above $200$~mol\,m$^{-3}$ are removed from the affected output, and each output is then winsorized at its 1st and 99th percentiles. From the 216--233 base samples with complete evaluations, the Jansen estimator~\cite{jansen1999analysis} gives the total-effect indices, with 95\,\% bootstrap intervals extending at most 0.10 from the leading SOH and $l_{\sei}$ indices, whereas the first-order estimator is omitted because it is unstable at this sample size. The excluded and removed runs lie in the upper part of the $m_{\crack}$ range, and a rank transformation of the unprocessed outputs gives the same dominant parameter for every output. A separate Morris screen with 30 trajectories gives the same ordering, while the reported Sobol indices provide accelerated-model screening evidence because their campaign uses \macs. Direct reference-solver sensitivity comparisons cover only the inferred subset.

\begin{figure}[t!]
\centering
\includegraphics[width=0.8\linewidth]{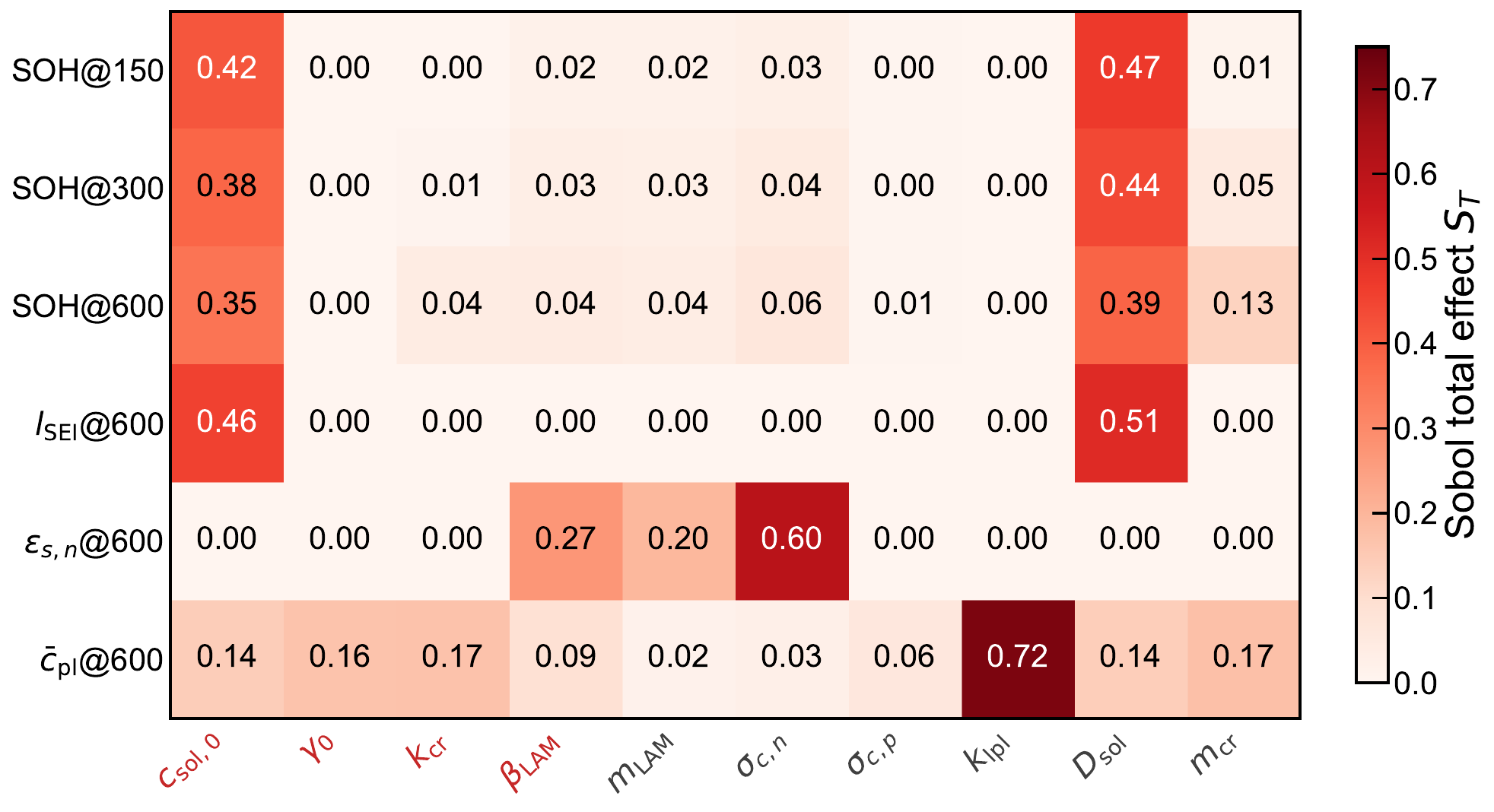}
\caption{Accelerated-model Sobol total-effect indices $S_T$ from the
Jansen estimator after clipping and winsorization of pathological runs.
Rows show SOH at 150, 300, and 600 cycles and SEI thickness,
negative-electrode active-material fraction, and mean plated-lithium
concentration at 600 cycles. Red labels mark the four estimated parameters.}
\label{fig:gsa}
\end{figure}

For SOH, the accelerated-model indices in Fig.~\ref{fig:gsa} show that $c_{\mathrm{sol},0}$ and $D_{\mathrm{sol}}$ account for 92, 84, and $70\,\%$ of the summed total effects at 150, 300, and 600 cycles. These parameters enter the SEI flux through their product in Eq.~\eqref{eq:sei}, so their individual indices do not imply separate identifiability. Fixing $D_{\mathrm{sol}}$ allows $c_{\mathrm{sol},0}$ to represent this identifiable product direction. The total effect of the fixed crack exponent $m_{\crack}$ increases from 0.01 to 0.13 between 150 and 600 cycles, marking a limitation of the fixed-exponent inference model.

\begin{samepage}
Under the accelerated-model qualification above, $\sigma_{c,n}$ controls $\varepsilon_{s,n}$ and $k_{\pl}$ controls $\bar c_{\pl}$, with both dominant parameters outside the inferred set. The inferred $\gamma_0$ and $k_{\crack}$ contribute little to capacity outside the high-$m_{\crack}$ corner, consistent with weak identification in Section~\ref{sec:diagnosis}.
\par
\end{samepage}

\FloatBarrier
\section{Posterior diagnostics and predictive assessment}
\label{app:suppl}

\subsection{Reference sampling diagnostics and posterior comparison}
\label{app:conv}

Table~\ref{tab:p1conv} lists the reference-MCMC diagnostics, with the retained 885 steps spanning approximately 18, 11, 11, and 9 autocorrelation times for $\beta_{\lam}$, $c_{\mathrm{sol},0}$, $k_{\crack}$, and $\gamma_0$, respectively. The available $16\,\%$ chain extension moves each median and interval edge by less than $2\,\%$ of its interval width, comparable to their Monte Carlo standard errors (median MCSEs in Table~\ref{tab:p1conv}). The prior-dominated, multimodal $\gamma_0$ interval still enters the truth-inclusion counts, with edge MCSEs of $0.025$--$0.042$. In Table~\ref{tab:p1conv}, $\tau$ is estimated on the full chain and the MCSEs treat walkers as chains, although walkers within an ensemble are dependent. The autocorrelation estimates still increase with chain length, so the reported ESS and MCSE values are finite-chain diagnostics rather than definitive precision estimates.

Two further ensembles of the corrected primary chain, started from new prior draws, reach the same maximum log posterior, and all four of their intervals contain the truth; the reported independently initialized ensembles assess the corrected posterior, rather than independently replicating the reference result.

\begin{table}[t!]
\centering
\caption{Reference-MCMC sampling diagnostics for the primary
shifted-truth 600-cycle L3 case with $32$ walkers and $1770$ steps, of
which the second half is retained: autocorrelation time $\tau$, retained steps
per walker divided by $\tau$, effective sample size (ESS), and the Monte
Carlo standard error (MCSE) of the median in logarithmic
coordinates $x_j=\log_{10}(\theta_j/\theta_j^{\mathrm{ref}})$. ESS and MCSE are finite-chain diagnostics subject to the ensemble-dependence limitation discussed in the text.}
\label{tab:p1conv}
\begin{tabular}{@{}lcccc@{}}
\toprule
Parameter & $\tau$ & (Steps/walker)$/\tau$ & ESS & Median MCSE \\
\midrule
$\beta_{\lam}$        & $48$  & $18$ & $594$ & $0.0006$ \\
$c_{\mathrm{sol},0}$  & $80$  & $11$ & $356$ & $0.0005$ \\
$k_{\crack}$          & $81$  & $11$ & $348$ & $0.006$ \\
$\gamma_0$            & $101$ & $9$  & $281$ & $0.015$ \\
\bottomrule
\end{tabular}
\end{table}

\begin{figure}[t!]
\centering
\includegraphics[width=0.66\linewidth]{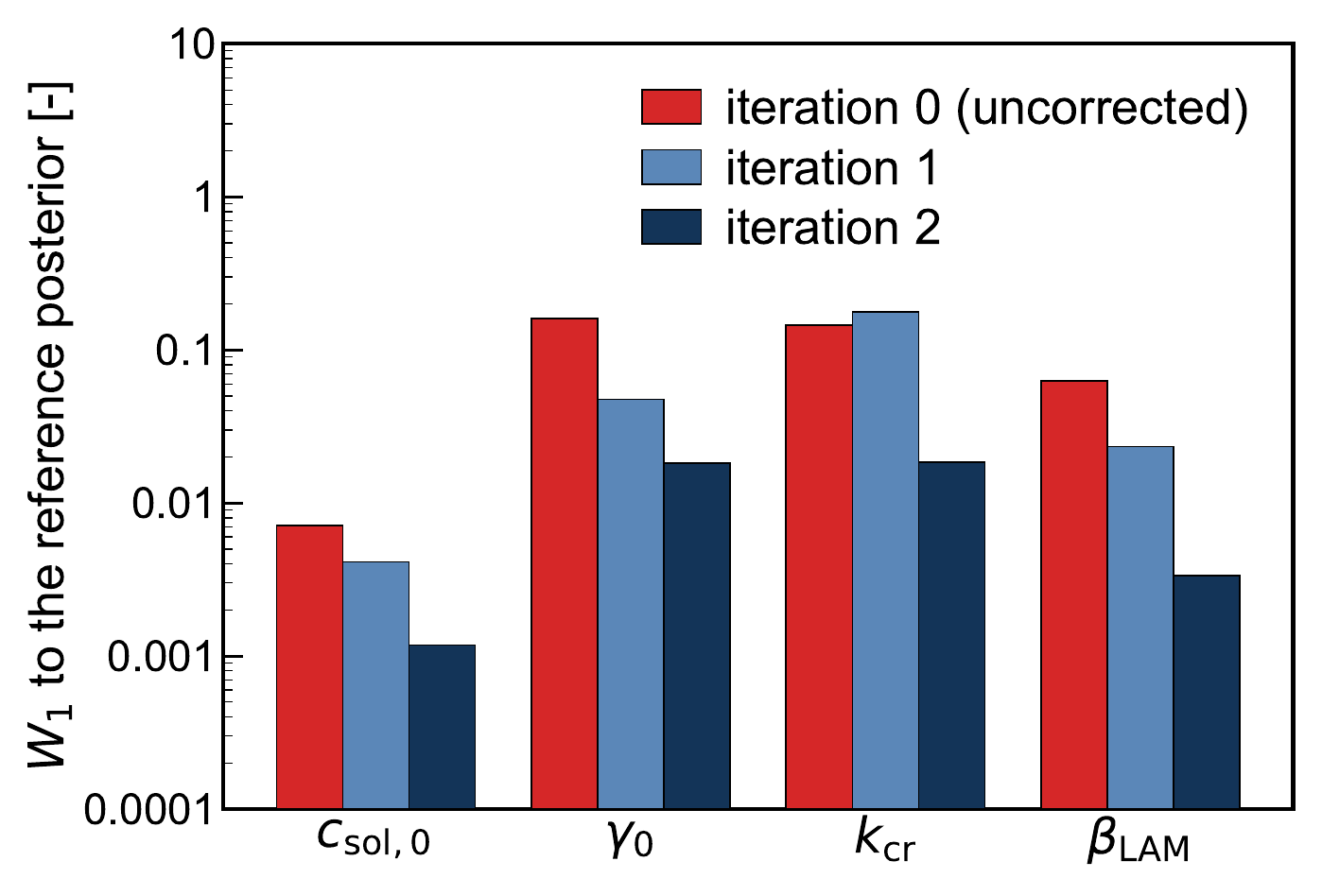}
\caption{Per-parameter Wasserstein-1 distance in logarithmic parameter
coordinates between the accelerated posterior and the direct reference
posterior for the primary shifted-truth 600-cycle L3 case. Iteration 0 is
uncorrected, and iterations 1 and 2 use one and two reference evaluations
for discrepancy updates, respectively.}
\label{fig:w1}
\end{figure}

Wasserstein distances in Fig.~\ref{fig:w1} track the discrepancy between the accelerated and sampled reference posteriors across correction iterations, whereas the MCMC diagnostics in Table~\ref{tab:p1conv} characterize sampling dependence and finite-chain precision. The marginal summaries in Table~\ref{tab:anchor} quantify the final posterior comparison in Fig.~\ref{fig:anchor}, with ``outside'' indicating an accelerated median outside the reference interval rather than exclusion of the generating truth.

\begin{table}[t!]
\centering
\caption{Marginal summaries of the posteriors in Fig.~\ref{fig:anchor}
in logarithmic coordinates $x_j=\log_{10}(\theta_j/\theta_j^{\mathrm{ref}})$.
The reference column gives the median and $95\,\%$ credible interval, and
the accelerated columns give medians before and after correction at iteration 2.
``Outside'' marks an accelerated median outside the reference interval.}
\label{tab:anchor}
\begin{tabular}{@{}lccc@{}}
\toprule
Coordinate & Reference & Corrected (acc) & Uncorrected (acc) \\
\midrule
$x_{c_{\mathrm{sol},0}}$ & $+0.045\,[+0.034,+0.053]$ & $+0.044$ & $+0.041$ \\
$x_{\gamma_0}$           & $+0.078\,[-0.237,+0.322]$ & $+0.100$ & $-0.071$ \\
$x_{k_{\crack}}$         & $+0.084\,[-0.062,+0.202]$ & $+0.096$ & $-0.051$ \\
$x_{\beta_{\lam}}$       & $-0.092\,[-0.111,-0.078]$ & $-0.089$ & $-0.147$~(outside) \\
\bottomrule
\end{tabular}
\end{table}
\FloatBarrier

\subsection{Predictive agreement and parameter recovery}
\label{app:ppc}

For each discharge curve, we take the median voltage residual in units of the observation noise standard deviation $\sigma_V$ over posterior draws at each sampling point and report the largest absolute median. In the primary 600-cycle L3 case, the maximum across curves falls from $8.7$ before correction to $3.1$ after correction, close to the corrected maximum of $3.0$ in the third case. After correction, the residual exceeds $2$ on 10 of 12 curves in the primary case and 9 of 12 in the third. The final posterior-median steps on the strongly identified subspace are small in both cases ($\lVert\Delta\hat{\mathbf x}\rVert=0.012$ and $0.007$, respectively), yet the marginal $95\,\%$ credible intervals include all four generating values in the primary case and none in the third (Section~\ref{subsec:boundary}).

\begin{figure}[t!]
\centering
\includegraphics[width=0.84\linewidth]{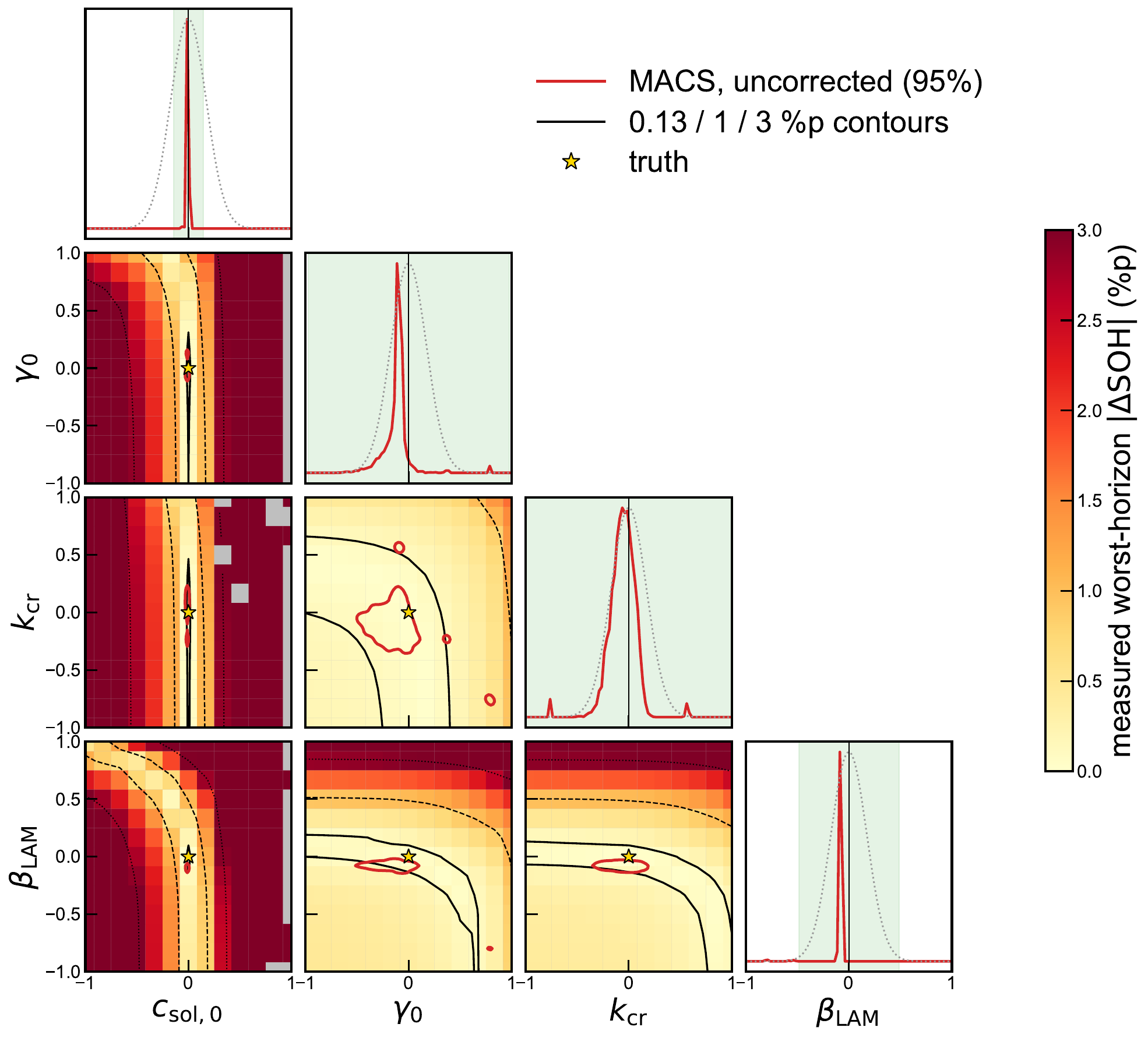}
\caption{Worst-horizon $|\Delta\mathrm{SOH}|$ (maximum over 150, 300,
and 600 cycles) on pairwise $13\times13$ slices spanning the marginal prior
ranges. The parameter axes use $x_j=\log_{10}(\theta_j/\theta_j^{\mathrm{ref}})$, with the nominal generating values at $\mathbf x=\mathbf 0$. Black contours mark 0.13, 1, and 3 SOH points, red contours the
uncorrected \macs\ posterior ($95\,\%$), and stars the truth. Diagonal
panels compare marginal posteriors with the dotted prior and shade the
per-axis range with $|\Delta\mathrm{SOH}|\le1$ point. SOH is normalized by the cycle-2 capacity of each run. At the generating parameters, the cycle-2 capacity is 3.84\,Ah and 0.13 SOH points corresponds to 5\,mAh. Grey cells mark failed evaluations (3.9\,\% of the grid points).}
\label{fig:rope}
\end{figure}

In the nominal synthetic case, a broad range of dead-lithium conversion and crack-growth rates gives similar state-of-health (SOH) predictions at 150, 300, and 600 cycles. On pairwise slices with the other two parameters fixed at their nominal values, predicted SOH varies little along the $\gamma_0$--$k_{\crack}$ ridge and is more sensitive to $c_{\mathrm{sol},0}$ and $\beta_{\lam}$ (Fig.~\ref{fig:rope}).

\FloatBarrier

\section{Calibration setup for the LG M50T cell}
\label{app:lg}

\subsection{Data and observations}
\label{app:lg-data}

The protocol in Section~\ref{subsec:lg-validation} follows the raw cycler files of Experiment~5~\cite{kirkaldy2024lithium}. The simulations omit the RPT and idle periods and run the aging cycles continuously, representing aging by cycle count rather than reproducing the complete elapsed-time record. At each RPT cycle number, the C/10 discharge capacity is computed at $25\,^\circ$C from the current state, which is then restored before cycling continues. The C/10 series contains the capacities of RPTs $k=1,\dots,15$ relative to RPT 0, and the 1\,C series contains the discharge capacity of cycle $78k+1$ relative to cycle 1. Taking the same position in every interval avoids the sawtooth pattern that the RPT interruptions impose on the cycle-by-cycle capacity. Capacity differences rather than absolute capacities enter the likelihood, removing a constant additive beginning-of-life capacity offset for each rate. This subtraction does not remove the dependence of subsequent degradation on the initial state or other fixed model parameters. The calibration uses $k=1,\dots,8$, giving 16 observations. The comparison uses the C/10 values of RPTs 9--15 (cycles 702--1170) and the 1\,C values of cycles 703--1093.

\subsection{Beginning-of-life parameterization}
\label{app:lg-bol}

The fixed parameters follow Chen et al.~\cite{chen2020development} and O'Kane et al.~\cite{o2022lithium}, except for four values set jointly from the beginning-of-life data of cells D and E of the same experiment, whose first C/10 discharge capacities ($4.860$ and $4.865$\,Ah) differ by $0.1\,\%$. The initial negative-electrode concentration $c_{n,0}=28{,}506$\,mol\,m$^{-3}$ and the positive active-material fraction $\varepsilon_{s,p,0}=0.556$ are fitted to the first C/10 discharge curves of both cells, with the negative active-material fraction held at $0.75$, and the initial positive-electrode concentration $c_{p,0}=17{,}164$\,mol\,m$^{-3}$ is the mean of fits to each cell's C/10 charge--discharge average (pseudo-OCV) curve. The positive-electrode conductivity, $0.028$\,S\,m$^{-1}$, is fitted to the C/2 and first 1\,C discharges of both cells.

\subsection{Model settings}
\label{app:lg-model}

Three settings differ from the synthetic study, and the range of the SEI molar volume is restricted. First, the crack-surface SEI thickness is limited to half the initial crack width, $w_{0,\crack}/2=7.5$\,nm. Growth stops once a crack is filled, and the film inside the cracks is excluded from the porosity reduction. Second, a discharge also ends when the minimum electrolyte concentration reaches zero, as in the corresponding PyBaMM option~\cite{sulzer2021pybamm}. Third, the solvent-diffusion SEI growth includes the consumption of ethylene carbonate (EC)~\cite{li2022modelling},
\begin{equation}
\frac{d\,l_{\sei}}{dt}=\frac{K_{\sei}}{l_{\sei}}\bigl[1-\beta_{\mathrm{EC}}\,(l_{\sei}-l_{\sei,0})\bigr],
\qquad
\beta_{\mathrm{EC}}=\frac{a_{n}V_{n}}{\bar v_{\sei}N_{\mathrm{EC},0}},
\qquad
N_{\mathrm{EC},0}=f_{\mathrm{EC}}\,c_{\mathrm{EC},0}V_{\mathrm{pore}},
\label{eq:ecfeed}
\end{equation}
where $a_n$ and $V_n$ are the initial specific surface area and volume of the negative electrode, $c_{\mathrm{EC},0}=4541$\,mol\,m$^{-3}$, and $V_{\mathrm{pore}}$ is the initial pore volume of the electrodes and separator. The solvent-inventory factor satisfies $f_{\mathrm{EC}}\ge1$ because the pores are initially filled with electrolyte, and Eq.~\eqref{eq:ecfeed} reduces to Eq.~\eqref{eq:sei} as $f_{\mathrm{EC}}\to\infty$. \macs\ advances $l_{\sei}$ by inverting the closed-form expression for $t(l_{\sei})$ obtained from Eq.~\eqref{eq:ecfeed} with Newton iteration. In addition, the SEI molar volume $\bar v_{\sei}$ is restricted to $0.100$--$0.110$ times its reference (literature) value of $9.585\times10^{-5}$\,m$^{3}$\,mol$^{-1}$, a range that corresponds to the molar volume of LiF. The upper bound of $\rho_{\sei}$, $10$ times its reference (literature) value of $2\times10^{5}$\,$\Omega$\,m, then limits the upper end of the film resistance per mole of SEI to approximately its literature value. These settings are selected by the fit within the calibration window and by the requirement that the simulations keep a positive electrolyte concentration to cycle 1170.

\subsection{Priors, likelihood, and discrepancy correction}
\label{app:lg-like}

Table~\ref{tab:lgprior} lists the log-uniform prior ranges. For each series $c\in\{\mathrm{C/10},\mathrm{1C}\}$ with $n_c=8$ observations, a Gaussian likelihood with unknown $\sigma_c$ and the Jeffreys prior $p(\sigma_c)\propto\sigma_c^{-1}$ gives, after marginalization,
\begin{equation}
\log L=-\sum_{c}\frac{n_c}{2}\log\mathrm{SSR}_c,
\qquad
\mathrm{SSR}_c=\sum_{i\in c}\bigl(d_i-g_i-y_i^{\acc}\bigr)^2 .
\label{eq:lgjeff}
\end{equation}
A parameter set whose simulation fails receives zero posterior density. \macs\ uses five warm-up cycles, and its skip blocks are truncated so that every observed cycle is resolved. The LAM-law exponents of Section~\ref{subsec:lamlaw} are retained for this protocol, and their effect is part of the measured gap. The injected electrolyte concentration is rescaled to conserve the salt content $\int\varepsilon_e c_e\,dx$, and both solvers use $30$\,s steps during constant-voltage charging. The point estimates for the discrepancy updates are obtained by differential evolution~\cite{storn1997differential}. At the optimum of the uncorrected posterior, the gap is largest at the first RPT. At the first corrected optimum, it is at most $22$\,mAh for C/10 and $15$\,mAh for 1\,C, with rms values of $10$ and $6$\,mAh, and this gap enters Eq.~\eqref{eq:lgjeff} for the final posterior.

\begin{table}[t!]
\centering
\caption{Log-uniform prior ranges and posterior medians with $95\,\%$ intervals for LG M50T cell D, as multiples of the reference values $\theta^{\mathrm{ref}}$ (the literature values of Table~\ref{tab:aset} and \ref{app:lg-model}; 1 for $f_{\mathrm{EC}}$). The 1\,C-only calibration omits the C/10 series from the likelihood.}
\label{tab:lgprior}
\begin{tabular}{@{}lccc@{}}
\toprule
Parameter & Prior range & Two series & 1\,C only \\
\midrule
$c_{\mathrm{sol},0}$ & $1$--$300$     & $60\,[48,86]$       & $59\,[45,86]$ \\
$\gamma_0$           & $0.1$--$10$    & $1.2\,[0.11,8.7]$   & $0.69\,[0.11,8.6]$ \\
$k_{\crack}$         & $0.1$--$10$    & $0.93\,[0.12,8.8]$  & $1.0\,[0.11,9.1]$ \\
$\beta_{\lam}$       & $1$--$50$      & $1.9\,[1.0,9.7]$    & $2.2\,[1.0,11]$ \\
$\bar v_{\sei}$      & $0.100$--$0.110$ & $0.104\,[0.100,0.110]$ & $0.105\,[0.100,0.110]$ \\
$\rho_{\sei}$        & $1$--$10$      & $6.1\,[1.2,9.3]$    & $2.6\,[1.0,9.5]$ \\
$f_{\mathrm{EC}}$    & $1$--$20$      & $2.6\,[1.2,15]$     & $4.0\,[1.2,17]$ \\
\bottomrule
\end{tabular}
\end{table}

\subsection{Sampling and prediction}
\label{app:lg-mcmc}

\begingroup\setstretch{1.47}
The final posterior is sampled with emcee~\cite{foremanmackey2013emcee} using its differential-evolution and snooker moves with weights $0.8$ and $0.2$. The 22 walkers run for 2000 steps, and the second half is retained. The mean acceptance fraction is $0.12$, and the autocorrelation times are 64--125 steps. The retained chain therefore spans 8--16 autocorrelation times, below the $50\tau$ heuristic of Section~\ref{subsec:mcmc}, so the intervals in Table~\ref{tab:lgprior} are subject to the same sampling-precision limitation as the reference chain (\ref{app:conv}). An evaluation stops when its log posterior, projected from the residuals of the completed observations, falls 25 units below the first corrected optimum. This projected-score rule introduces a further approximation whose effect on the sampled posterior has not been quantified. The 1\,C-only calibration uses the same priors and settings with its own two discrepancy updates and 1200 steps, with autocorrelation times of 60--82 steps.

Predictions propagate 100 posterior draws with the reference solver to cycle 1170. The \macs\ comparison in Section~\ref{subsec:lg-validation} propagates the same draws with \macs\ and adds the reference-minus-\macs\ difference evaluated at the posterior median over the same horizon. The predictive band adds Gaussian noise with $\sigma_c^2$ drawn from its conditional inverse-gamma distribution with shape $n_c/2$ and scale $\mathrm{SSR}_c/2$ for each draw. In all draws of both calibrations, the minimum electrolyte concentration stays above $540$\,mol\,m$^{-3}$ to cycle 1170.\par\endgroup

\FloatBarrier

\section{Reference-solver and observation-sensitivity comparisons}
\label{app:verification}

For the four-step protocol with rest, refining the spatial grids and time step together changes the reference solution over 600 cycles at the primary synthetic generating parameters. The root-mean-square differences on the voltage and discharge-capacity observation grids are $2.9$\,mV and $6.0$\,mAh, respectively. Both exceed the corresponding observation-noise scales ($1$\,mV and $5$\,mAh), so the synthetic calibration comparisons quantify agreement with the reference solver at the production discretization. In a separate comparison at nominal parameters using unmatched grids, the reference discharge capacity at cycle 600 exceeds the PyBaMM value by $1.18\,\%$ at the production discretization and $0.92\,\%$ after refinement.

We computed the observation Jacobians by central differences in logarithmic parameter coordinates. At $h=0.05$, all four parameters show larger relative differences between solvers for voltage sensitivity than for discharge-capacity sensitivity (\mbox{Table~\ref{tab:verification}}). Reducing $h$ to 0.02 changes the Jacobian columns for the strongly identified parameters by $4$--$15\,\%$ within each solver.

\begin{table}[t!]
\centering
\caption{Relative differences (\%) in noise-weighted sensitivities between \macs\ and the reference solver. Ranges span the values at the synthetic truth and the corrected posterior median.}
\label{tab:verification}
\begingroup
\small
\setstretch{1.05}
\begin{tabular}{@{}lcccc@{}}
\toprule
Observation & $c_{\mathrm{sol},0}$ & $\gamma_0$ & $k_{\crack}$ & $\beta_{\lam}$ \\
\midrule
Discharge capacity (L1) & 4 & 9--12 & 11--13 & 4 \\
Voltage (L3) & 9--10 & 23--33 & 26--30 & 26--28 \\
\bottomrule
\end{tabular}
\endgroup
\end{table}

\FloatBarrier

\bibliography{refs}
 
\end{document}